\documentclass[aps,pra,twocolumn,superscriptaddress,floatfix,longbibliography,nofootinbib]{revtex4-2}

\usepackage[utf8]{inputenc}
\usepackage[T1]{fontenc}
\usepackage{amsmath,amssymb,mathtools,bm}
\usepackage{dsfont}
\usepackage{graphicx}
\usepackage{xcolor}
\usepackage[colorlinks=true,linkcolor=blue!60!black,citecolor=blue!60!black,urlcolor=blue!60!black]{hyperref}

\newcommand{\1}{\mathds{1}}
\newcommand{\x}{\mathbf{x}}
\newcommand{\y}{\mathbf{y}}
\newcommand{\xt}{\tilde{\mathbf{x}}}
\newcommand{\xbar}{\bar{\mathbf{x}}}
\newcommand{\Tr}{\operatorname{Tr}}
\usepackage{orcidlink}
\begin{document}

\title{Energy-based quantum diffusion model and associative memory with a single qudit}

\author{Marcin P{\l}odzie{\'n}\,\orcidlink{0000-0002-0835-1644}}
\email{marcin.plodzien@uj.edu.pl}
\affiliation{Institute of Theoretical Physics, Faculty of Physics, Astronomy and Applied Computer Science, Jagiellonian University, {\L}ojasiewicza 11, 30-348 Krak{\'o}w, Poland}

\date{December 30, 2026}

\begin{abstract}
Recalling a stored image and generating a new one can both be understood as a descent in an energy landscape. We propose an energy-based quantum diffusion model in which classical images are embedded into Hermitian operators acting on a single qudit. Each pixel is represented by its own operator, and the intensities of an image combine these operators into a Hamiltonian, whose ground-state energy forms the landscape over the space of images. The operators are trained such that a measurement of the qudit moves a noisy image downhill, towards the images of the data. Without random kicks this descent completes an image from a part of it, and the qudit acts as an associative memory, whereas in the presence of the kicks it turns noise into new images of a requested class. If the operators commute, each level stores a single image, as in a classical associative memory, and the number of levels limits the number of classes which can be generated. Non-commuting operators replace these separate images by a continuous family, so that even a qubit is not bound by this limit, and a finite temperature makes the generated images more varied. As the gradients of the loss function are given analytically by expectation values, the training can be formulated entirely in terms of measurements, which opens the route to generative learning with many-qudit energy-based models.
\end{abstract}

\maketitle

\section{Introduction}

Generative modelling is one of the main tasks of machine learning, in which a set of examples (e.g., images) is given and one constructs a procedure which returns new examples of the same kind. In the diffusion models~\cite{SohlDickstein2015,Song2019,Ho2020} this task is solved by the removal of noise, i.e., in the training noise is added to the examples and the model learns to remove it, whereas in the generation one starts from pure noise and applies many small denoising steps, each of them followed by a weaker random kick. The denoising moves the example downhill in an energy, whose valleys for weak noise are located where the data are~\cite{LeCun2006,Hyvarinen2005,Vincent2011}, so that a new example is generated by a noisy descent in an energy landscape~\cite{Du2019}.

\begin{figure}[t]
\centering
\includegraphics[width=\columnwidth]{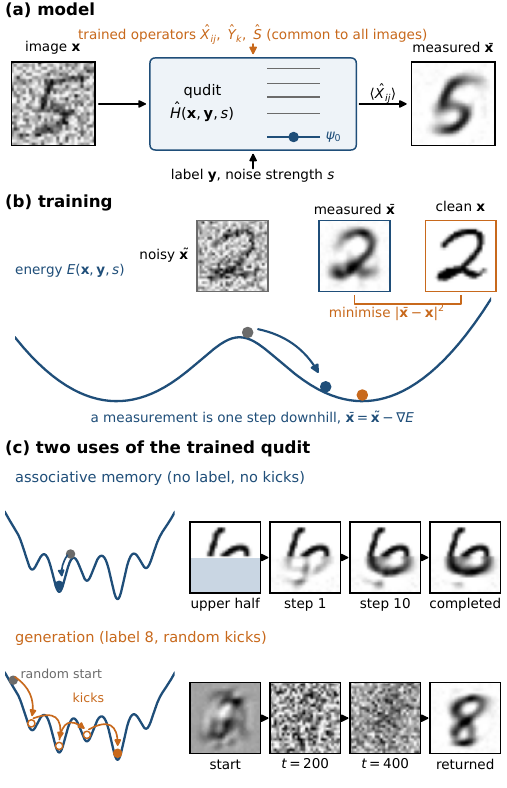}
\caption{Scheme of the method. (a) Model. The image, the label and the noise strength enter the Hamiltonian of the qudit as numbers, whereas the trained operators are common to all images. The expectation values of the pixel operators in the ground state (or in the Gibbs state) form the measured image. (b) Training. Noise is added to a clean image, and the image measured for the noisy one lies one step downhill in the energy. The operators are trained so that this step leads to the clean image. (c) Two uses of the same trained qudit. As an associative memory it completes an image from its upper half, and with a label and random kicks of decreasing strength it generates a new image. The landscapes are sketched for a single coordinate, and the images are computed for a trained qudit with $d=8$ (MNIST).}
\label{fig:scheme}
\end{figure}

This idea has been transferred to quantum systems by applying the noise to quantum states, which are restored by a trained quantum circuit, so that new quantum states are generated~\cite{Zhang2024,Cacioppo2023,Kwun2025,Chen2026,Quinn2026}. The noise of a quantum device can also be used as a resource for the diffusion~\cite{Parigi2024}, and for classical images the network which removes the noise can be replaced by a parametrised quantum circuit~\cite{Kolle2024} or by a quantum reservoir with a trained classical readout~\cite{Franco2026}. In the latter two cases the quantum system is a denoising function, and the energy landscape does not appear explicitly.

For the classical models it is the energy landscape which connects the diffusion models with the associative memories. In the Hopfield model~\cite{Hopfield1982,Amit1985} the patterns are stored in the minima of an energy, and a corrupted pattern is restored by a descent towards the closest minimum. It has been shown that the diffusion models are associative memories of the same type~\cite{Ambrogioni2024,Hoover2023}. For a finite set of examples the exact denoising step is identical with the recall step of a modern Hopfield network in which these examples are stored~\cite{Krotov2016,Demircigil2017,Ramsauer2020}, and the generation of new examples and the recall of the stored ones are two regimes of the same dynamics~\cite{Biroli2024}. On the quantum side, associative memories have been introduced for patterns stored in a superposition of quantum states~\cite{Ventura2000,Trugenberger2001}, and they have been considered for networks of many spins~\cite{Rotondo2018,Rebentrost2018,LabayMora2024,Kimura2025}.

The above relation suggests that a quantum diffusion model can be constructed directly from the energy of a quantum system. A suitable energy is provided by the operator embedding, in which each feature of the data is represented by a Hermitian operator, and the values of the features together with their operators determine a Hamiltonian~\cite{Abanov2026,Steinacker2021,Candelori2026}. Recently, such an embedding has been used for the classification of images with a single qudit~\cite{Plodzien2026classifier}. An image is assigned there to the class with the lowest ground-state energy, and the minima of the trained energy are prototypes of the classes. The ground state of a Hamiltonian which is determined by the data has been considered also for supervised learning on a quantum processor~\cite{Molteni2026,Abanov2026comment} and for the generation of images without training~\cite{Tian2026}.

In this work we propose such a quantum diffusion model, in which the energy landscape is the ground-state energy of a single qudit as a function of the image (Fig.~\ref{fig:scheme}). The classical images are embedded into Hermitian operators, i.e., each pixel, each class and the noise strength is represented by its own trained operator acting on the qudit. A noisy image together with a label and the noise strength combines these operators into a Hamiltonian, and the denoised image is given by the expectation values of the pixel operators in its ground state or in its Gibbs state. This measurement is equivalent to one step downhill in the energy of the qudit. The operators are trained so that the step removes the noise, and the trained operators are used in two ways. Without a label and without random kicks the qudit is an associative memory, which completes an image from a part of it. With a label and with random kicks of decreasing strength it generates new images of the requested class. For commuting operators the qudit reduces to a dense associative memory, in which each level stores one image, and the number of levels limits the number of classes which can be generated in the ground state. We show that non-commuting operators remove this limit, and we study how the variety of the images is related to the shape of the landscape and to the temperature. In contrast to the classification of Ref.~\cite{Plodzien2026classifier}, in which the operators are trained to separate the classes of given images, the energy depends here also on the noise strength and its gradient is trained to restore the images, so that the same qudit can generate and complete them. The model differs from the quantum generative models which are based on the statistics of measurement outcomes~\cite{Liu2018,Benedetti2019,Amin2018,Kieferova2017}, since the image is given by expectation values, as in Refs.~\cite{Romero2019,Barthe2025}.

The paper is organised as follows. In Sec.~\ref{sec:preliminaries} we introduce the energy-based models, the associative memories, the diffusion models and the quantum Hamiltonian of classical data. The quantum diffusion model is defined in Sec.~\ref{sec:model}, its training and the generation of images are described in Secs.~\ref{sec:training} and~\ref{sec:generation}, and its relation to the associative memories is derived in Sec.~\ref{sec:memory}. The measures of quality and variety and the results are presented in Sec.~\ref{sec:results}, and the conclusions are given in Sec.~\ref{sec:discussion}.

\section{Preliminaries}
\label{sec:preliminaries}

The model combines three concepts, namely an energy landscape whose minima store patterns, the removal of noise in the diffusion models, and a quantum Hamiltonian which is defined by classical data.

\subsection{Energy-based models}
\label{sec:ebm}

Let $\mathcal D$ denote a set of examples $\x\in\mathbb R^{n}$, e.g., images with $n$ pixels, which are drawn from an unknown probability density. An energy-based model~\cite{LeCun2006} approximates this density by the Boltzmann form
\begin{equation}
p_\theta(\x)=\frac{e^{-E_\theta(\x)}}{Z_\theta},\qquad Z_\theta=\int d\x\,e^{-E_\theta(\x)} ,
\label{eq:ebm}
\end{equation}
where the energy $E_\theta(\x)$ with trainable parameters $\theta$ forms a landscape over the space of the data, whose valleys are located after the training where the data are. The normalisation $Z_\theta$ is an integral over all possible examples, which cannot be computed in general. In the following, however, only the gradient of the energy is needed,
\begin{equation}
\nabla_{\x}E_\theta(\x)=-\nabla_{\x}\ln p_\theta(\x) ,
\label{eq:score}
\end{equation}
in which $Z_\theta$ does not appear. The gradient of the logarithm of the density with respect to the data is called the score~\cite{Hyvarinen2005}, and it points towards the examples with a larger probability density, i.e., downhill in the energy landscape.

The same landscape can be used for two tasks, namely for the generation and for the recall. New examples are generated by a descent in the presence of noise, i.e., by the Langevin dynamics
\begin{equation}
\x\leftarrow\x-\eta\,\nabla_{\x}E_\theta(\x)+\sqrt{2\eta}\,\bm\xi ,
\label{eq:langevin}
\end{equation}
where $\eta$ is the size of the step and $\bm\xi$ is a vector of independent standard Gaussian variables which is drawn anew at each step. For a small $\eta$ and a large number of steps the distribution of $\x$ approaches $p_\theta$~\cite{Roberts1996,Du2019}, since the noise compensates the descent. Without noise, on the other hand, the descent ends in a minimum,
\begin{equation}
\nabla_{\x}E_\theta(\x)=0 ,
\label{eq:minimum}
\end{equation}
which is determined by the valley in which the descent has started. The minima can therefore be regarded as patterns which are stored in the model, and this is the principle of the associative memory.

\subsection{Associative memories}
\label{sec:hopfield}

An associative memory returns a stored pattern if a corrupted or incomplete version of this pattern is given~\cite{Hopfield1982,Amit1985}. To this end, $N$ patterns $\mathbf m_1,\dots,\mathbf m_N\in\mathbb R^n$ are encoded in the minima of an energy. The simplest choice is half of the squared distance to the nearest pattern,
\begin{equation}
E_{\rm near}(\x)=\min_{\nu}\,\tfrac12\lvert\x-\mathbf m_\nu\rvert^2 ,
\label{eq:nearest}
\end{equation}
where $\lvert\mathbf a\rvert^2=\sum_i a_i^2$. Since this energy has a kink at the borders between the valleys, it is replaced by a smooth one, for which each pattern is considered as a level with the energy $\lvert\x-\mathbf m_\nu\rvert^2/2$, and instead of the lowest level one takes the free energy of all the levels at a temperature $T$,
\begin{equation}
F_{\rm mem}(\x)=-\frac1\beta\ln\sum_{\nu=1}^{N}e^{-\beta\lvert\x-\mathbf m_\nu\rvert^2/2} ,
\label{eq:hopfield}
\end{equation}
where $\beta=1/T$ is the inverse temperature. For large $\beta$ its minima lie close to the patterns, and in the limit $\beta\to\infty$ the sum is dominated by the nearest pattern and Eq.~\eqref{eq:nearest} is recovered. Equation~\eqref{eq:hopfield} is the energy of a dense associative memory~\cite{Krotov2016,Demircigil2017} with continuous variables, which is also called the modern Hopfield network~\cite{Ramsauer2020}.

A stored pattern is recalled by a descent of this energy, whose gradient is given by
\begin{equation}
\nabla F_{\rm mem}(\x)=\sum_{\nu=1}^{N}p_\nu(\x)\,(\x-\mathbf m_\nu) ,
\label{eq:grad_mem}
\end{equation}
where the Boltzmann weights of the patterns read
\begin{equation}
p_\nu(\x)=\frac{e^{-\beta\lvert\x-\mathbf m_\nu\rvert^2/2}}{\sum_{\nu'}e^{-\beta\lvert\x-\mathbf m_{\nu'}\rvert^2/2}} .
\label{eq:weights}
\end{equation}
Since the weights sum up to one, a step downhill of unit length replaces the input by the weighted mean of the patterns,
\begin{equation}
\x-\nabla F_{\rm mem}(\x)=\sum_{\nu=1}^{N}p_\nu(\x)\,\mathbf m_\nu .
\label{eq:attention}
\end{equation}
For large $\beta$ the nearest pattern is returned, whereas for small $\beta$ all the patterns are averaged. For patterns of equal norm this step is the attention operation of the transformer networks, in which the input is the query and the patterns are the keys and the values~\cite{Ramsauer2020}.

\subsection{Diffusion models}
\label{sec:diffusion}

A diffusion model~\cite{SohlDickstein2015,Song2019,Ho2020} makes use of a whole family of landscapes, one for each strength of the noise. Let us add Gaussian noise of strength $s$ to the examples,
\begin{equation}
\xt=\x+s\,\bm\varepsilon ,\qquad \x\in\mathcal D ,
\label{eq:noising}
\end{equation}
where the entries of $\bm\varepsilon$ are independent standard Gaussian variables, and let us denote by $p_s(\xt)$ the probability density of the noisy examples. The corresponding energy is defined as
\begin{equation}
E_s(\xt)=-s^2\ln p_s(\xt) .
\label{eq:noisy_energy}
\end{equation}
For small $s$ the valleys of $E_s$ lie at the examples, whereas for large $s$ the examples are smeared out and a single broad valley remains. A descent during which $s$ is slowly decreased therefore leads from pure noise, for which the starting point is irrelevant, to the data.

The descent requires the gradient of $E_s$ at each noise strength, and this gradient is learned by the removal of noise. To this end, one introduces a function $\mathbf D(\xt,s)$, called the denoiser, which receives a noisy example and returns an estimate of the clean one. Its loss function is the squared distance between this estimate and the clean example, averaged over the data set and over the noise,
\begin{equation}
\mathcal L_{\rm den}(s)=\mathbb E_{\x\in\mathcal D}\,\mathbb E_{\bm\varepsilon}\,\bigl\lvert\mathbf D(\x+s\,\bm\varepsilon,s)-\x\bigr\rvert^2 ,
\label{eq:denoising}
\end{equation}
where $\mathbb E$ denotes the statistical average over the variable given in the subscript, whereas the angle brackets are reserved in this paper for the quantum expectation values. The minimum of $\mathcal L_{\rm den}$ is attained if $\mathbf D$ is the mean of all the clean examples which are compatible with $\xt$, each of them weighted with the probability that the noise has changed it into $\xt$,
\begin{equation}
\mathbf D(\xt,s)=\frac{\mathbb E_{\x\in\mathcal D}\,\x\,e^{-\lvert\xt-\x\rvert^2/2s^2}}{\mathbb E_{\x\in\mathcal D}\,e^{-\lvert\xt-\x\rvert^2/2s^2}} .
\label{eq:posterior}
\end{equation}
The denominator is proportional to the density $p_s(\xt)$ of the noisy examples, and its gradient contains the factor $(\x-\xt)/s^2$ under the average, so that $s^2\nabla\ln p_s(\xt)=\mathbf D(\xt,s)-\xt$. With the energy of Eq.~\eqref{eq:noisy_energy} one obtains~\cite{Vincent2011,Saremi2019}
\begin{equation}
\mathbf D(\xt,s)=\xt-\nabla E_s(\xt) .
\label{eq:tweedie}
\end{equation}
The optimal denoiser thus performs one step of unit length downhill in the landscape $E_s$, and a measurement of the qudit has the same form, see Sec.~\ref{sec:model}.

With the trained denoiser a new example is generated by the repetition of the step
\begin{equation}
\x\leftarrow\x-\eta\,\bigl[\x-\mathbf D(\x,s_t)\bigr]+\sqrt{2\eta}\,s_t\,\bm\xi ,
\label{eq:annealed}
\end{equation}
where $t$ is the number of the step, $s_t$ is a decreasing sequence of noise strengths, $\eta$ is a small number, and $\bm\xi$ is a vector of independent standard Gaussian variables which is drawn anew at each step~\cite{Song2019}. This is the Langevin dynamics of Eq.~\eqref{eq:langevin} for the density $p_{s_t}$, i.e., for the energy $E_{s_t}/s_t^2$, with the size of the step $\eta s_t^2$, since the product of the two is $\eta\nabla E_{s_t}=\eta\,[\x-\mathbf D(\x,s_t)]$ according to Eq.~\eqref{eq:tweedie}. The example is moved by the fraction $\eta$ of the way towards its denoised version, i.e., downhill, and it is kicked in a random direction. As $s_t$ decreases, the broad valley splits into separate ones, first into those of different classes and later into those of different examples, and the random kicks decide in which of them the example remains, so that each run leads to a different example.

If an example of a given class is requested, e.g., the image of a chosen digit, the label $\y$ of the class is an additional input of the denoiser. For a fraction of the training examples the label is removed, so that the same model learns to denoise with the label, $\mathbf D(\x,s,\y)$, and without it, $\mathbf D(\x,s)$. The difference of the two estimates is the direction in which the label moves the image. In the generation this direction can be amplified~\cite{HoSalimans2022},
\begin{equation}
\mathbf D_g=\mathbf D(\x,s,\y)+g\,\bigl[\mathbf D(\x,s,\y)-\mathbf D(\x,s)\bigr] ,
\label{eq:guidance}
\end{equation}
where $g\ge0$ is called the label amplification in the following. For $g=0$ the model with the label is used without a change, and for $g>0$ the features which distinguish the requested class are enhanced.

The relation to the associative memory is obtained if the data consist of $N$ training examples $\mathbf m_\nu$. The density $p_s$ is then a sum of $N$ Gaussian functions of width $s$ centred at the examples, and Eq.~\eqref{eq:noisy_energy} gives
\begin{equation}
E_s(\x)=-s^2\ln\sum_{\nu=1}^{N}e^{-\lvert\x-\mathbf m_\nu\rvert^2/2s^2}+{\rm const} .
\label{eq:diffusion_memory}
\end{equation}
This is the energy of Eq.~\eqref{eq:hopfield} at the inverse temperature $\beta=1/s^2$, and the exact denoising step is the recall step of Eq.~\eqref{eq:attention}. An exact diffusion model is therefore an associative memory of its training examples~\cite{Ambrogioni2024,Hoover2023}, and at the end of the generation it returns one of them~\cite{Biroli2024}. New examples are obtained if the trained landscape is smoother than Eq.~\eqref{eq:diffusion_memory}, so that the generation does not end at the single training examples.

\subsection{Quantum Hamiltonian of classical data}
\label{sec:embedding}

The energy landscape of a quantum system is obtained by means of an operator embedding~\cite{Abanov2026,Steinacker2021,Plodzien2026classifier}, in which the pixel $(i,j)$ of an image $\x$ with $L$ rows and $L$ columns is represented by a Hermitian $d\times d$ matrix $\hat X_{ij}$, which acts on the Hilbert space of a qudit with $d$ levels. The matrices are the same for all images, whereas the intensities $x_{ij}$ of the given image enter as numbers in the image Hamiltonian
\begin{equation}
\hat H_{\mathcal X}(\x)=\frac12\sum_{i,j=1}^{L}\bigl(\hat X_{ij}-x_{ij}\1\bigr)^2 .
\label{eq:image_h}
\end{equation}
Each term is the squared deviation of a pixel operator from the value of the pixel. If the operators, which all act on the same qudit, commute with each other, there is a basis of common eigenstates, in which all the pixels have definite values, whereas for non-commuting operators the variances of all the pixel operators cannot in general vanish at the same time.

In a normalised state $|\psi\rangle$ the expectation values
\begin{equation}
\bar x_{ij}(\psi)=\langle\psi|\hat X_{ij}|\psi\rangle
\label{eq:image_of_state}
\end{equation}
form an image $\xbar(\psi)$, which is assigned to the state. For each pixel one has $\langle(\hat X_{ij}-x_{ij}\1)^2\rangle=(\bar x_{ij}-x_{ij})^2+\langle\hat X_{ij}^2\rangle-\bar x_{ij}^2$, and the sum over the pixels gives~\cite{Abanov2026}
\begin{equation}
\langle\psi|\hat H_{\mathcal X}(\x)|\psi\rangle=\tfrac12\lvert\xbar(\psi)-\x\rvert^2+\tfrac12\sigma_X^2(\psi) ,
\label{eq:energy_identity}
\end{equation}
where
\begin{equation}
\sigma_X^2(\psi)=\sum_{i,j=1}^{L}\bigl[\langle\psi|\hat X_{ij}^2|\psi\rangle-\bar x_{ij}(\psi)^2\bigr]
\label{eq:variance_x}
\end{equation}
is the sum of the variances of the pixel operators. The ground state is thus a compromise between an image close to the input and small quantum fluctuations.

\section{Model}
\label{sec:model}

In the following, we propose a quantum diffusion model which is based on the energy of a single qudit. The denoising function $\mathbf D$ of Sec.~\ref{sec:diffusion} is replaced by a measurement performed on the qudit, whose Hamiltonian is defined by the noisy image, the label and the noise strength.

\subsection{Data and operators}

We consider grey-scale images of $L^2$ pixels in $L$ rows and $L$ columns, and a training set $\mathcal D$ of $N_{\rm tr}$ such images with known classes $k\in\{1,\dots,K\}$. The intensities $x_{ij}$ ($i,j=1,\dots,L$) are rescaled to the interval $[0,1]$. The class is represented by the class vector $\y\in\mathbb R^K$. For class $k$ it is equal to the vector $\mathbf e_k$ with the entry one at the position $k$ and zeros elsewhere, and it is equal to the zero vector when no label is given.

The input of the model thus consists of the $L^2$ intensities $x_{ij}$, of the $K$ entries $y_{k'}$ of the class vector, and of the noise strength $s$. Each of these numbers is represented by its own Hermitian operator on the Hilbert space $\mathcal H=\mathbb C^d$ of the qudit, i.e., the intensities by the pixel operators $\hat X_{ij}$, the entries of the class vector by the class operators $\hat Y_{k'}$~\cite{Plodzien2026classifier}, and the noise strength by a single noise operator $\hat S$. By means of $\hat S$ the state of the qudit depends on the strength of the noise, so that strong and weak noise can be removed in a different way.

All the operators are expanded in the identity $\hat\Lambda_0=\1$ and the $d^2-1$ traceless generalised Gell-Mann matrices $\hat\Lambda_\mu$, normalised as $\Tr[\hat\Lambda_\mu\hat\Lambda_\nu]=2\delta_{\mu\nu}$ for $\mu,\nu\ge1$~\cite{Kimura2003,Bertlmann2008},
\begin{equation}
\hat X_{ij}=\sum_{\mu=0}^{d^2-1}w_{ij,\mu}\,\hat\Lambda_\mu ,\qquad
\hat Y_{k'}=\sum_{\mu=0}^{d^2-1}v_{k',\mu}\,\hat\Lambda_\mu ,
\label{eq:parametrisation}
\end{equation}
and $\hat S=\sum_{\mu}q_\mu\hat\Lambda_\mu$. The real coefficients $w_{ij,\mu}$, $v_{k',\mu}$ and $q_\mu$ are the trained parameters of the model. There are $(L^2+K+1)\,d^2$ of them, and no constraint is needed in the training, since the operators are Hermitian for any real coefficients.

\begin{figure}[!t]
\centering
\includegraphics[width=\columnwidth]{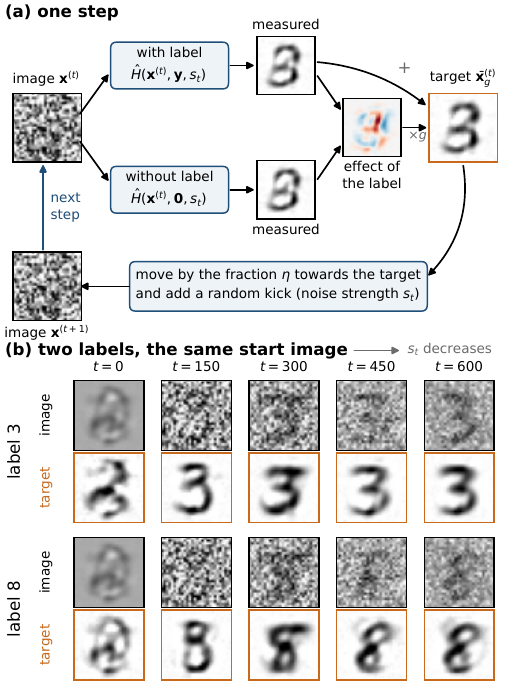}
\caption{Generation of new images. (a) One step, here for the label $3$. The current image defines the Hamiltonian of the qudit, once with the label and once without it, and an image is measured in each of the two ground states (or Gibbs states). Their difference (red and blue for positive and negative values) is the effect of the label. It is multiplied by $g$ and added to the image measured with the label, which gives the target, Eq.~\eqref{eq:target}. The current image is moved by a small fraction of the way towards the target, a random kick is added, and the result is the input of the next step, Eq.~\eqref{eq:update}. (b) Complete runs for two labels with the same start image and the same random kicks. The images remain noisy, whereas the targets develop into images of the requested classes, and the last target is returned. The images are computed for a trained qudit with $d=8$ in the ground state (MNIST).}
\label{fig:generation}
\end{figure}

\subsection{Hamiltonian, measured image and class energies}

The Hamiltonian of Eq.~\eqref{eq:image_h} is extended by analogous terms for the class vector and for the noise strength,
\begin{equation}
\begin{split}
\hat H(\x,\y,s)={}&\hat H_{\mathcal X}(\x)+\frac12\sum_{k'=1}^{K}\bigl(\hat Y_{k'}-y_{k'}\1\bigr)^2\\
&+\frac12\bigl(\hat S-s\1\bigr)^2 .
\end{split}
\label{eq:hamiltonian}
\end{equation}
The operators are common to all images, whereas the image, the label and the noise strength enter as numbers, and the expansion of the squares gives
\begin{equation}
\begin{split}
\hat H(\x,\y,s)={}&\hat A-\sum_{i,j=1}^{L}x_{ij}\hat X_{ij}-\sum_{k'=1}^{K}y_{k'}\hat Y_{k'}-s\hat S\\
&+\tfrac12\bigl(\lvert\x\rvert^2+\lvert\y\rvert^2+s^2\bigr)\1 ,
\end{split}
\label{eq:expanded}
\end{equation}
where $\hat A=\frac12\bigl(\sum_{ij}\hat X_{ij}^2+\sum_{k'}\hat Y_{k'}^2+\hat S^2\bigr)$ is the same for all inputs. The image thus acts on the qudit like an external field, and each image defines its own Hamiltonian. For a given label and noise strength there is, however, a single energy landscape for the whole data set, namely the ground-state energy as a function of the image, in which each image is one point. The landscape without a label is used in the recall, and those of the requested class at decreasing noise strengths are used in the generation.

We denote by $|\psi_0(\x,\y,s)\rangle$ the ground state of this Hamiltonian (assumed to be nondegenerate) and by $E(\x,\y,s)$ its energy. The measured image consists of the expectation values of the pixel operators in the ground state,
\begin{equation}
\bar x_{ij}(\x,\y,s)=\langle\psi_0(\x,\y,s)|\hat X_{ij}|\psi_0(\x,\y,s)\rangle .
\label{eq:measured_image}
\end{equation}
Since $\partial\hat H/\partial x_{ij}=x_{ij}\1-\hat X_{ij}$, the Hellmann--Feynman theorem~\cite{Feynman1939} gives
\begin{equation}
\frac{\partial E}{\partial x_{ij}}=x_{ij}-\bar x_{ij},\qquad\text{i.e.,}\qquad \xbar=\x-\nabla_{\x}E .
\label{eq:hf}
\end{equation}
The measurement of the qudit is therefore one step of unit length downhill in the landscape of its ground-state energy. It has the same form as the recall step of Eq.~\eqref{eq:attention} and as the denoising step of Eq.~\eqref{eq:tweedie}. If the measured image is trained to be the denoised one, one has $\nabla_{\x}E=\x-\xbar\approx\x-\mathbf D=\nabla_{\x}E_s$, so that the ground-state energy $E(\x,\y,s)$ is an approximation of the energy $E_s$ of Eq.~\eqref{eq:noisy_energy} for the images of the given label, up to a term which does not depend on $\x$.

The same relation holds at a finite temperature $T=1/\beta$, for which the ground state is replaced by the Gibbs state
\begin{equation}
\hat\rho(\x,\y,s)=\frac{e^{-\beta\hat H(\x,\y,s)}}{\Tr[e^{-\beta\hat H(\x,\y,s)}]} ,
\label{eq:gibbs}
\end{equation}
and the ground-state energy by the free energy
\begin{equation}
F_\beta(\x,\y,s)=-\frac1\beta\ln\Tr[e^{-\beta\hat H(\x,\y,s)}] .
\label{eq:free_energy}
\end{equation}
The measured image is then given by
\begin{equation}
\bar x_{ij}=\Tr[\hat\rho\,\hat X_{ij}]=x_{ij}-\frac{\partial F_\beta}{\partial x_{ij}} ,
\label{eq:gibbs_image}
\end{equation}
since $\partial F_\beta/\partial x_{ij}=\Tr[\hat\rho\,\partial\hat H/\partial x_{ij}]$ holds for any Hermitian operators. In this case $\beta$ is an additional trained parameter, and the temperature $T$ of the qudit should be distinguished from the strength $s_t$ of the classical random kicks in the generation.

According to Eq.~\eqref{eq:parametrisation} the measured image is determined by the expectation values $n_\mu=\langle\hat\Lambda_\mu\rangle$ with $n_0=1$,
\begin{equation}
\bar x_{ij}=\sum_{\mu=0}^{d^2-1}w_{ij,\mu}\,n_\mu ,
\label{eq:bloch}
\end{equation}
so that $d^2-1$ measured values give all the $L^2$ pixels. Moreover, a pure state of a $d$-level system is specified by $2d-2$ real numbers. For fixed operators the images measured in the ground state therefore lie on a surface of at most $2d-2$ dimensions in the space $\mathbb R^{L^2}$ of images, whatever the input is.

The same qudit can also be used as a classifier~\cite{Plodzien2026classifier}, if the noise strength is set to a small fixed value $s_{\min}$ and the ground-state energies for the $K$ candidate labels are compared,
\begin{equation}
E_k(\x)=E(\x,\mathbf e_k,s_{\min}) ,\qquad k=1,\dots,K ,
\label{eq:class_energy}
\end{equation}
where the predicted class is the one with the lowest energy, or with the lowest free energy in the case of the Gibbs state.

\section{Training}
\label{sec:training}

In the training [Fig.~\ref{fig:scheme}(b)] the qudit learns to remove noise, as in Sec.~\ref{sec:diffusion}, and to classify the images.

\subsection{Loss function and training procedure}

The loss function consists of two terms, the first of which measures how well the noise is removed. For a training image $\x$ with class vector $\y$ we draw a noise strength $s$ and a noise vector $\bm\varepsilon$, and we form the noisy image $\xt=\x+s\,\bm\varepsilon$. The reconstruction loss is the squared distance between the image measured for $\xt$ and the clean image,
\begin{equation}
\begin{split}
\ell_{\rm rec}&=\bigl\lvert\,\xbar(\xt,\y',s)-\x\,\bigr\rvert^2\\
&=\sum_{i,j=1}^{L}\bigl[\bar x_{ij}(\xt,\y',s)-x_{ij}\bigr]^2 .
\end{split}
\label{eq:rec_loss}
\end{equation}
The class vector $\y'$ is equal to $\y$ with probability $1-p_{\rm drop}$ and to the zero vector otherwise, so that the qudit learns to remove the noise also without the label, as required in Eq.~\eqref{eq:guidance}. The noise strength is drawn from the interval $[s_{\min},s_{\max}]$ with a uniform distribution of $\ln s$, i.e., weak and strong noise are equally represented on the logarithmic scale.

In the second term, by which the qudit is trained as a classifier, the class energies of Eq.~\eqref{eq:class_energy} are turned as in Ref.~\cite{Plodzien2026classifier} into the class probabilities
\begin{equation}
p(k\,|\,\x)=\frac{e^{-\gamma E_k(\x)}}{\sum_{k'=1}^{K}e^{-\gamma E_{k'}(\x)}}
\label{eq:class_prob}
\end{equation}
with a trained positive number $\gamma$, and the loss of an image $\x$ of class $k$ is the cross-entropy
\begin{equation}
\ell_{\rm ce}=-\ln p(k\,|\,\x) .
\label{eq:ce_loss}
\end{equation}

The total loss is the weighted sum
\begin{equation}
\mathcal L=\mathbb E_{\x\in\mathcal D}\,\mathbb E_{s,\bm\varepsilon,\y'}\,\ell_{\rm rec}+c\;\mathbb E_{\x\in\mathcal D}\,\ell_{\rm ce}
\label{eq:loss}
\end{equation}
with a fixed weight $c$, where $\mathcal D$ is the set of the $N_{\rm tr}$ training images with their labels. In the numerical calculation the averages are replaced by the mean over a randomly drawn minibatch.

The four fixed numbers $s_{\min}$, $s_{\max}$, $p_{\rm drop}$ and $c$ have been chosen from preliminary calculations and have not been optimised systematically. For $s_{\max}=1.5$ the length of the noise vector is several times larger than the distance between two typical images, and for $s_{\min}=0.05$ it is small in comparison with the range of the intensities. With $p_{\rm drop}=0.15$ most of the training examples keep their label, and the weight $c=10$ compensates that the cross-entropy is much smaller than the reconstruction loss.

The training starts from random coefficients and $\gamma=1$. At each step the noise strength, the noise vector and the decision whether the label is removed are drawn independently for each image of the minibatch, and the ground states are computed by an exact diagonalisation. All the coefficients together with $\ln\gamma$ (and with $\ln\beta$ in the case of the Gibbs state) are then updated by means of the Adam optimisation algorithm~\cite{Kingma2014}. For the numerical parameters see Appendix~\ref{app:numerics}.

\subsection{Training from measured observables}
\label{sec:gradient}

The gradients of the loss function can be obtained from measurements performed on the qudit. The density matrix $\hat\rho$ of the qudit, in the ground state or in the Gibbs state, is determined by the $d^2-1$ expectation values
\begin{equation}
n_\mu=\langle\hat\Lambda_\mu\rangle=\Tr[\hat\rho\,\hat\Lambda_\mu] ,\qquad \mu=1,\dots,d^2-1 ,
\label{eq:measured_values}
\end{equation}
which are the components of the generalised Bloch vector, and it is given by
\begin{equation}
\hat\rho=\frac1d\,\1+\frac12\sum_{\mu=1}^{d^2-1}n_\mu\hat\Lambda_\mu .
\label{eq:tomography}
\end{equation}
The values $n_\mu$ are measured by a quantum state tomography~\cite{Thew2002}, in which each of them is a combination of measured probabilities, see Appendix~\ref{app:gradient}, and their number is fixed by the number of levels and does not depend on the number of pixels.

The reconstruction loss contains the measured image $\bar x_{ij}=\sum_\mu w_{ij,\mu}n_\mu$ of Eq.~\eqref{eq:bloch}, and the cross-entropy contains the class energies, i.e., the expectation values of the Hamiltonian, which is also a linear combination of $\1$ and of the matrices $\hat\Lambda_\mu$. For the Gibbs state the class free energies $F_\beta=\Tr[\hat\rho\hat H]-T\,\mathcal S(\hat\rho)$ contain in addition the entropy $\mathcal S(\hat\rho)=-\Tr[\hat\rho\ln\hat\rho]$, which is not an expectation value of an observable, but which can be calculated from the density matrix of Eq.~\eqref{eq:tomography}.

Let us consider the reconstruction loss of one training example, and let us denote by $\mathbf r=\xbar(\xt,\y',s)-\x$ its residual. For an arbitrary image $\x'$ and any coefficient $\theta$ of the operators we define
\begin{equation}
G_\theta(\x')=\langle\psi_0(\x',\y',s)|\,\partial_\theta\hat H(\x',\y',s)\,|\psi_0(\x',\y',s)\rangle ,
\label{eq:G}
\end{equation}
which according to the Hellmann--Feynman theorem is equal to $\partial_\theta E(\x',\y',s)$. The derivative of the loss is $\partial_\theta\ell_{\rm rec}=2\sum_{ij}r_{ij}\,\partial_\theta\bar x_{ij}$, since the clean image does not depend on $\theta$. The measured image is itself a derivative of the energy, Eq.~\eqref{eq:hf}, and the exchange of the two derivatives gives
\begin{equation}
\frac{\partial\bar x_{ij}}{\partial\theta}=-\frac{\partial}{\partial x'_{ij}}\frac{\partial E}{\partial\theta}=-\frac{\partial G_\theta}{\partial x'_{ij}} .
\label{eq:exchange}
\end{equation}
The sum over the pixels is then a derivative of $G_\theta$ along the residual, which is obtained from two shifted images,
\begin{equation}
\begin{split}
\frac{\partial\ell_{\rm rec}}{\partial\theta}&=-2\,(\mathbf r\cdot\nabla_{\x'})\,G_\theta(\x')\Big|_{\x'=\xt}\\
&=-\lim_{\delta\to0}\frac{G_\theta(\xt+\delta\mathbf r)-G_\theta(\xt-\delta\mathbf r)}{\delta} .
\end{split}
\label{eq:gradient}
\end{equation}

For a pixel coefficient the observable is $\partial\hat H/\partial w_{ij,\mu}=\frac12\{\hat X_{ij}-x'_{ij}\1,\hat\Lambda_\mu\}$, and it acts on the Hilbert space of a single qudit, so that it is a linear combination of $\1$ and of the matrices $\hat\Lambda_\mu$. The gradient is therefore a linear function of the values $n_\mu^{\pm}$ of Eq.~\eqref{eq:measured_values}, which are measured for the two shifted images $\xt\pm\delta\mathbf r$. For $\mu\ge1$ it reads
\begin{equation}
\begin{split}
\frac{\partial\ell_{\rm rec}}{\partial w_{ij,\mu}}={}&-\frac{1}{\delta}\sum_{\nu,\kappa=1}^{d^2-1}d_{\mu\nu\kappa}\,w_{ij,\nu}\bigl(n_\kappa^{+}-n_\kappa^{-}\bigr)\\
&-\frac{w_{ij,0}-\tilde x_{ij}}{\delta}\bigl(n_\mu^{+}-n_\mu^{-}\bigr)\\
&+r_{ij}\bigl(n_\mu^{+}+n_\mu^{-}\bigr)+O(\delta^2) ,
\end{split}
\label{eq:rec_measured}
\end{equation}
with the symmetric structure constants $d_{\mu\nu\kappa}=\Tr[\{\hat\Lambda_\mu,\hat\Lambda_\nu\}\hat\Lambda_\kappa]/4$ of the Gell-Mann matrices.

For the cross-entropy the values $n_\mu^{(k')}$ are measured in the $K$ states of the clean image with the candidate labels $\mathbf e_{k'}$. For an image of class $k$ they enter the gradient through the differences between the correct and the predicted class probabilities,
\begin{equation}
N_\mu=\sum_{k'=1}^{K}\bigl[\delta_{kk'}-p(k'\,|\,\x)\bigr]\,n_\mu^{(k')} ,
\label{eq:N}
\end{equation}
and for $\mu\ge1$ one finds
\begin{equation}
\begin{split}
\frac{\partial\ell_{\rm ce}}{\partial w_{ij,\mu}}=\gamma\Bigl[&(w_{ij,0}-x_{ij})\,N_\mu\\
&+\sum_{\nu,\kappa=1}^{d^2-1}d_{\mu\nu\kappa}\,w_{ij,\nu}\,N_\kappa\Bigr] .
\end{split}
\label{eq:ce_measured}
\end{equation}
The gradient of the total loss of Eq.~\eqref{eq:loss} is the average of $\partial\ell_{\rm rec}/\partial w_{ij,\mu}+c\,\partial\ell_{\rm ce}/\partial w_{ij,\mu}$ over the training examples. The residual and the class probabilities in Eqs.~\eqref{eq:rec_measured} and~\eqref{eq:ce_measured} are calculated from the same measured values, and the derivatives with respect to $w_{ij,0}$ and to the coefficients of the class and noise operators are also linear in them, see Appendix~\ref{app:gradient}.

Thus, for one training example the gradient with respect to all the coefficients is obtained from $3+K$ states, namely those of the noisy image, of the two shifted images and of the $K$ candidate labels, and the tomography is performed for each of them. For the Gibbs state the same equations hold with the expectation values in $\hat\rho$.

For a finite shift the error of the symmetric difference in Eq.~\eqref{eq:gradient} is quadratic in $\delta$, whereas the statistical error of a measured $G_\theta$ is amplified by $1/\delta$, so that on a device $\delta$ has to be chosen as a compromise between the two.

In the numerical simulations of this work the gradients are computed by automatic differentiation, and Eq.~\eqref{eq:gradient} has been verified against it. The training from a finite number of measurements is considered in Sec.~\ref{sec:finite}.

\section{Generation of new images}
\label{sec:generation}

A new image is generated by the noisy descent of Sec.~\ref{sec:diffusion}, in which the denoiser is replaced by the measurement of the trained qudit [Figs.~\ref{fig:scheme}(c) and~\ref{fig:generation}]. The images and the random kicks are classical, whereas the direction of each step is provided by the qudit. The start image is not taken from the data, but it consists of the expectation values of the pixel operators in a Haar-random state $|\phi\rangle$ of the qudit,
\begin{equation}
x^{(0)}_{ij}=\langle\phi|\hat X_{ij}|\phi\rangle .
\label{eq:start}
\end{equation}
This choice is a convention, since the start image is forgotten after the first steps, and for MNIST a start from the zero image leads to generated images of the same quality and variety.

For a requested class $k$ with the class vector $\y=\mathbf e_k$ the image is then updated $\tau$ times, while the noise strength decreases geometrically from $s_{\max}$ to $s_{\rm stop}$,
\begin{equation}
s_t=s_{\max}\left(\frac{s_{\rm stop}}{s_{\max}}\right)^{t/(\tau-1)} ,\qquad t=0,\dots,\tau-1 .
\label{eq:schedule}
\end{equation}
At each step the current image $\x^{(t)}$ defines two Hamiltonians, one with the label and one without it, and the images measured in the two ground states are combined as in Eq.~\eqref{eq:guidance},
\begin{equation}
\begin{split}
\xbar_g^{(t)}={}&\xbar(\x^{(t)},\y,s_t)\\
&+g\,\bigl[\xbar(\x^{(t)},\y,s_t)-\xbar(\x^{(t)},\mathbf 0,s_t)\bigr] .
\end{split}
\label{eq:target}
\end{equation}
The result is the target towards which the image is moved. Its entries are restricted to the range of the intensities, i.e., values below $0$ are replaced by $0$ and values above $1$ by $1$, since otherwise a fraction of the generated images ends in a stable state in which a large part of the pixel values lies outside this range. A small step towards the target and a random kick give the next image,
\begin{equation}
\x^{(t+1)}=\x^{(t)}-\eta\,\bigl[\x^{(t)}-\xbar_g^{(t)}\bigr]+\sqrt{2\eta}\,s_t\,\bm\xi^{(t)} ,
\label{eq:update}
\end{equation}
where $\bm\xi^{(t)}$ is a vector of independent standard Gaussian variables. After the last step the target is evaluated once more at the noise strength $s_{\rm stop}$, and it is returned as the generated image.

According to Eq.~\eqref{eq:hf}, the update of Eq.~\eqref{eq:update} is for $g=0$ a noisy descent in the landscape $E(\x,\y,s_t)$ of the requested class, and for $g>0$ in the landscape $(1+g)E(\x,\y,s_t)-g\,E(\x,\mathbf 0,s_t)$, as long as the restriction to $[0,1]$ is not active. Unless stated otherwise we use $\tau=600$, $\eta=0.05$, $s_{\rm stop}=0.4$ and $g=3$, which were selected in preliminary calculations by the same measures of Sec.~\ref{sec:measures} by which the results are evaluated, without a separate validation set.

The generation is performed by means of measured observables, since the qudit enters only through the expectation values of the pixel operators. The current image $\x^{(t)}$, the label and the noise strength are stored on a classical computer and determine the Hamiltonian of Eq.~\eqref{eq:hamiltonian}. The qudit is prepared in the ground state or in the Gibbs state of this Hamiltonian, the $d^2-1$ observables $\hat\Lambda_\mu$ are measured, and all the pixels of the measured image follow from Eq.~\eqref{eq:bloch}. The next image is then calculated from Eq.~\eqref{eq:update} and determines the Hamiltonian of the next step, so that for $g>0$ a generated image requires $2(\tau+1)$ different states.

The generated image is a set of expectation values, in contrast to the generative models in which an example is a single outcome of a projective measurement~\cite{Liu2018,Benedetti2019}, and each state has to be prepared many times. If each observable is measured independently $M$ times, the statistical error of the estimated $\langle\hat\Lambda_\mu\rangle$ leads according to Eq.~\eqref{eq:bloch} to the variance
\begin{equation}
{\rm Var}\,\bar x_{ij}=\frac1M\sum_{\mu=1}^{d^2-1}w_{ij,\mu}^2\,\bigl[\langle\hat\Lambda_\mu^2\rangle-\langle\hat\Lambda_\mu\rangle^2\bigr]
\label{eq:shots}
\end{equation}
of the measured pixels, which acts in addition to the random kicks. In a simulation for MNIST with $d=8$ and $g=3$ in the ground state, a thousand measurements of each observable are sufficient to preserve the class of most images, whereas about ten times more are required until the differences between the images of one class are no longer dominated by the statistical error.

\section{Qudit as an associative memory}
\label{sec:memory}

The images which are generated by the descent of Sec.~\ref{sec:generation} are determined by the shape of the energy landscape, i.e., by the patterns which are stored in it. For commuting operators these patterns are found exactly. The qudit is then the associative memory of Sec.~\ref{sec:hopfield} with one image in each level, so that the number of levels limits the number of classes which can be generated in the ground state. For non-commuting operators the single patterns are replaced by a continuous family of images, for which this limit does not hold.

\subsection{One image in each level}

If all the operators commute with each other, they are diagonal in one basis $|\ell\rangle$ of the Hilbert space. Let us denote by $\mathbf m_\ell\in\mathbb R^{L^2}$, $\mathbf c_\ell\in\mathbb R^{K}$ and $u_\ell$ the vectors of the diagonal elements $\langle\ell|\hat X_{ij}|\ell\rangle$ and $\langle\ell|\hat Y_{k'}|\ell\rangle$, and the number $\langle\ell|\hat S|\ell\rangle$, respectively. The Hamiltonian of Eq.~\eqref{eq:hamiltonian} is then diagonal with the elements
\begin{equation}
e_\ell(\x,\y,s)=\tfrac12\lvert\x-\mathbf m_\ell\rvert^2+\tfrac12\lvert\y-\mathbf c_\ell\rvert^2+\tfrac12(s-u_\ell)^2 ,
\label{eq:levels}
\end{equation}
i.e., each level of the qudit stores one image $\mathbf m_\ell$ together with its label and its noise strength. In the Gibbs state one obtains
\begin{equation}
F_\beta(\x,\y,s)=-\frac1\beta\ln\sum_{\ell=0}^{d-1}e^{-\beta e_\ell(\x,\y,s)} ,
\label{eq:commuting_f}
\end{equation}
which is the energy of Eq.~\eqref{eq:hopfield} for the $d$ joint patterns $(\mathbf m_\ell,\mathbf c_\ell,u_\ell)$. The measured image and the measured class operators read
\begin{equation}
\Tr[\hat\rho\hat X_{ij}]=\sum_{\ell}p_\ell\,(\mathbf m_\ell)_{ij} ,\qquad \Tr[\hat\rho\hat Y_{k'}]=\sum_\ell p_\ell\,(\mathbf c_\ell)_{k'} ,
\label{eq:commuting_attention}
\end{equation}
with the populations $p_\ell=e^{-\beta e_\ell}/\sum_{\ell'}e^{-\beta e_{\ell'}}$. Thus, a measurement of the commuting qudit is one step of the attention operation of Eq.~\eqref{eq:attention}, in which the populations of the levels are the attention weights. In the ground state ($\beta\to\infty$) the image of the lowest level is returned, and the minimisation of the ground-state energy of Eq.~\eqref{eq:image_h} over the training images is then the clustering of the data around $d$ centres~\cite{Abanov2026}.

\subsection{Continuous family of images}

If the operators do not commute, the images are no longer attached to the single levels, and the density matrix takes the place of the attention weights. For the ground state Eq.~\eqref{eq:energy_identity} gives
\begin{equation}
E(\x)=\min_{\lVert\psi\rVert=1}\Bigl[\tfrac12\lvert\x-\xbar(\psi)\rvert^2+\tfrac12\sigma_X^2(\psi)\Bigr] ,
\label{eq:continuous_memory}
\end{equation}
where the terms of the label and of the noise strength have been omitted. This expression has the form of Eq.~\eqref{eq:nearest}, i.e., of a search for the nearest pattern, in which the $d$ patterns are replaced by the images $\xbar(\psi)$ of all pure states, each of them with the additional cost $\sigma_X^2(\psi)/2$. For commuting operators the minimum is attained at one of the $d$ common eigenstates, for which the variances vanish. For non-commuting operators the ground state changes continuously with the input as long as it is nondegenerate, and the images which can be returned form a family of at most $2d-2$ dimensions~\cite{Abanov2026}. Memories with a continuous family of patterns have been considered also for classical models~\cite{Santos2025}.

The images which are equal to their own measured image are the stationary points of $E$ at the given label and noise strength, and the stable ones among them are its minima. The minima can be separate points or continuous sets, as for the qubit of Sec.~\ref{sec:qubit} without the label, for which all the points of a circle have the same energy.

\subsection{Limit on the number of generated classes}
\label{sec:bound}

Commuting operators store a finite number of images, and this limits the number of classes which can be generated in the ground state. We assume that the pixel operators commute with each other and with all the operators $\hat Y_{k'}$ and $\hat S$. The Hamiltonian then commutes with each $\hat X_{ij}$, and the ground state can be chosen as one of the common eigenstates of the pixel operators. Two levels with different images have the same energy only on a hyperplane in the space of images, which is reached after a random kick with probability zero. For any image, label and noise strength the measured image thus belongs to the finite set
\begin{equation}
\xbar(\x,\y,s)\in\{\mathbf m_0,\dots,\mathbf m_{d-1}\} .
\label{eq:finite_set}
\end{equation}

Without the label amplification ($g=0$) the generated image is one of these $d$ images. Let $R_k$ denote the fraction of the images generated for the class $k$ which are assigned to this class. Since a classifier assigns each of the $d$ images to one class, $R_k$ is different from zero for at most $d$ classes. If the same number of images is requested for each class, the fraction $R$ of all the generated images which are assigned to the requested class fulfils
\begin{equation}
R=\frac1K\sum_{k=1}^{K}R_k\le\frac dK .
\label{eq:bound}
\end{equation}

With the label amplification ($g>0$) the generated image is a combination $(1+g)\,\mathbf m_\ell-g\,\mathbf m_{\ell'}$ of two of the stored images, measured with and without the label. There are at most $d^2$ such combinations, and the restriction to $[0,1]$ does not increase their number, which gives
\begin{equation}
R\le\min\Bigl(1,\frac{d^2}{K}\Bigr) .
\label{eq:bound_g}
\end{equation}

For exact expectation values both limits depend only on the last measurement, so that they hold for any number of steps, for any random kicks and for any finite number of generated images. They do not apply to the Gibbs state, in which weighted means of the stored images are returned. A share $R$ above the limit in the ground state therefore implies that at least one of the pixel operators does not commute with another operator of the model.

\subsection{Qubit with an arbitrary number of classes}
\label{sec:qubit}

For non-commuting operators the number of classes is not limited by the number of levels, as is shown by the example of images with two pixels and a qubit with the operators
\begin{equation}
\hat X_1=\tfrac12\1+a\,\hat\sigma_x ,\quad \hat X_2=\tfrac12\1+a\,\hat\sigma_z ,\quad \hat Y_k=h\,\mathbf u_k\cdot\hat{\bm\sigma} ,
\label{eq:qubit}
\end{equation}
and $\hat S=0$, where $\hat{\bm\sigma}=(\hat\sigma_x,\hat\sigma_z)$, $0<a\le\frac12$, $h>0$, and $\mathbf u_1,\dots,\mathbf u_K$ are different unit vectors in the plane. The squares of the Pauli matrices are proportional to the identity, e.g., $(\hat X_1-x_1\1)^2=[a^2+(x_1-\frac12)^2]\1-2a(x_1-\frac12)\hat\sigma_x$, so that for the label $\y=\mathbf e_k$ the Hamiltonian reads
\begin{equation}
\hat H=-\bigl[a\,(\x-\tfrac12\mathbf 1)+h\,\mathbf u_k\bigr]\cdot\hat{\bm\sigma}+{\rm const} ,
\label{eq:qubit_h}
\end{equation}
where $\mathbf 1=(1,1)$. The measured image is $\xbar=\frac12\mathbf 1+a\,\mathbf n$, where $\mathbf n=\langle\hat{\bm\sigma}\rangle$ is the unit vector along the square bracket, since the ground state of $-\mathbf b\cdot\hat{\bm\sigma}$ is polarised along $\mathbf b$. For $h\to\infty$ one finds $\mathbf n\to\mathbf u_k$, and the qubit returns for each label the image $\frac12\mathbf 1+a\,\mathbf u_k$. The $K$ images are different from each other, and a suitable classifier therefore gives $R\to1$ for any $K$, although $d=2$ and $g=0$.

In the same limit the generated images of a class become identical, i.e., their variety vanishes. The non-commuting operators thus allow the qubit to address many classes by the label, which does not imply that the images within a class are varied. Therefore, the number of classes and the variety within a class are studied separately in the following.

\subsection{Response of the measured image}
\label{sec:response}

Within the continuous family the measured image follows the input, and the images of one class are the more varied the stronger this response is. It is described by the susceptibility of the ground state. With the excited states $|\psi_m\rangle$ and the energies $\epsilon_m$ the perturbation theory in $\x$ gives (see Appendix~\ref{app:response})
\begin{equation}
\chi_{ij,kl}=\frac{\partial\bar x_{ij}}{\partial x_{kl}}=2\,{\rm Re}\sum_{m=1}^{d-1}\frac{\langle\psi_0|\hat X_{ij}|\psi_m\rangle\langle\psi_m|\hat X_{kl}|\psi_0\rangle}{\epsilon_m-\epsilon_0} .
\label{eq:chi}
\end{equation}
This matrix is positive semidefinite, its rank does not exceed $2d-2$, and it vanishes if the pixel operators commute with each other and with all the other operators. In this case the returned image does not change until the lowest level is replaced by another one. According to Eq.~\eqref{eq:hf} the matrix of the second derivatives of the energy is $\1-\chi$, so that a point with $\x=\xbar(\x)$ is a minimum if all the eigenvalues $c_a$ of $\chi$ are smaller than one, and the energy increases only slowly along the soft directions with $c_a\approx1$. These are directions in the space of images for fixed trained operators, and they should be distinguished from the barren plateaus~\cite{McClean2018}, in which the gradient of the loss function with respect to the trained parameters vanishes exponentially with the number of qubits. For the generation with the restriction to $[0,1]$ the points without a further change of the image are fixed points of the update, at which the gradient of the energy need not vanish for the pixels at the boundary of this interval.

The label amplification combines the ground states with and without the label, so that without the restriction to $[0,1]$ the response becomes $(1+g)\chi_{\y}-g\chi_{\mathbf 0}$, where the index denotes the class vector. This matrix can have negative eigenvalues and a rank larger than $2d-2$, although at most $2d-2$ of its eigenvalues are positive, since the second term only lowers them.

At a finite temperature more directions are available. For a unit vector $\mathbf a$ in the space of images and the operator $\hat A_{\mathbf a}=\sum_{ij}a_{ij}\hat X_{ij}$, the response of the image measured in the Gibbs state is given by (see Appendix~\ref{app:response})
\begin{equation}
\mathbf a^{T}\chi_\beta\,\mathbf a=\beta\int_0^1\!dt\,\Tr\bigl[\hat\rho^{\,t}\,\delta\hat A_{\mathbf a}\,\hat\rho^{\,1-t}\,\delta\hat A_{\mathbf a}\bigr] ,
\label{eq:chi_beta}
\end{equation}
where $\delta\hat A_{\mathbf a}=\hat A_{\mathbf a}-\1\Tr[\hat\rho\hat A_{\mathbf a}]$. Since all the eigenvalues of $\hat\rho$ are positive, this expression vanishes only if $\hat A_{\mathbf a}$ is proportional to the identity, so that the rank of $\chi_\beta$ is equal to the number of linearly independent traceless parts of the pixel operators, which is at most $d^2-1$. The Gibbs state can therefore respond in more directions than a single ground state, although the rank does not determine how strong the response in each of them is.

For small deviations from a minimum of the ground-state energy the update of Eq.~\eqref{eq:update} at $g=0$, a small $\eta$ and a constant noise strength $s$ leads to the variance $s^2/(1-c_a)$ of the image along the direction $a$, and the variance of the returned image is (see Appendix~\ref{app:response})
\begin{equation}
v_a=\frac{c_a^2\,s^2}{1-c_a} .
\label{eq:variance}
\end{equation}
Thus, in this approximation the returned images vary only along the directions in which the ground state responds to the input.

\section{Results}
\label{sec:results}

The model is applied to the images of MNIST~\cite{LeCun1998} and Fashion-MNIST~\cite{Xiao2017} ($L=28$, $K=10$). The same trained operators are used for the recall of incomplete images and, with the label and the random kicks, for the generation of new ones.

\subsection{Measures of quality and variety}
\label{sec:measures}

The generated images are compared with test images which have not been used in the training. Two properties are of main interest, namely whether an image belongs to the requested class, and how different the images of one class are.

The first property is measured by the right-class share $R$, i.e., the fraction of the generated images which are assigned to the requested class by an independent classifier. We use two classifiers which are not related to the qudit, namely a multinomial logistic regression trained on the pixel intensities, which is used unless stated otherwise, and a more accurate convolutional neural network.

The second property is measured by the variety $V$, for which we compute the Euclidean distance of each image to the nearest other image of the same class and average it over the images and the classes,
\begin{equation}
V=\frac{\mathbb E_{a\in{\rm gen}}\,\min_{b\neq a}\lvert\x_a-\x_b\rvert}{\mathbb E_{a\in{\rm test}}\,\min_{b\neq a}\lvert\x_a-\x_b\rvert} ,
\label{eq:variety}
\end{equation}
where $a$ and $b$ denote images of the same class, the averages are taken over the generated and over the test images, respectively, and the numbers of both are equal. Thus, $V=1$ for images which are as different from each other as the real ones, and $V=0$ if each generated image has an identical copy within its class. This number does not distinguish different shapes from noise, so that it has to be considered together with $R$ and with the images themselves.

\subsection{Recall of incomplete images}
\label{sec:recall}

\begin{figure}[t]
\centering
\includegraphics[width=\columnwidth]{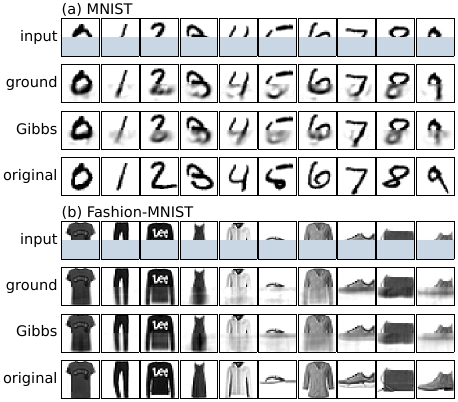}
\caption{Recall of test images from their upper half by a qudit with $d=8$, for (a) MNIST and (b) Fashion-MNIST. The rows show the input with the hidden pixels (shaded), the images restored in the ground state and in the Gibbs state, and the original images. No label and no kicks are used. The first test image of each class is shown (one training). For $300$ test images and three trainings, the share of the images assigned to the correct class by the convolutional network increases from $61\%$ to $84\pm3\%$ (ground state) and $87\pm1\%$ (Gibbs state) for MNIST, and from $57\%$ to $82\pm3\%$ and $82\pm2\%$ for Fashion-MNIST.}
\label{fig:recall}
\end{figure}

The defining property of an associative memory, i.e., the restoration of a pattern from a part of it, is tested by hiding one half of the pixels of a test image, while no label is given to the qudit. The visible pixels are kept fixed, whereas the hidden ones are set to zero at the beginning and are replaced at each step by the measured ones,
\begin{equation}
x_{ij}\leftarrow\bar x_{ij}(\x) \quad\mbox{for the hidden pixels} ,
\label{eq:recall}
\end{equation}
until the image hardly changes. The operators are those which have been trained for the generation, and the noise strength is fixed at the small value $s_{\min}$.

Each step lowers the energy $E(\x,\mathbf 0,s_{\min})$ or leaves it unchanged. Let $|\psi_0\rangle$ be the ground state for the image $\x$, and let $\x'$ be the image in which the hidden pixels have been replaced by those measured in this state. Then
\begin{equation}
E(\x)=\langle\psi_0|\hat H(\x)|\psi_0\rangle\ge\langle\psi_0|\hat H(\x')|\psi_0\rangle\ge E(\x') ,
\label{eq:recall_energy}
\end{equation}
where the label and the noise strength have been omitted. The first inequality follows from Eq.~\eqref{eq:energy_identity}, since for the same state the variances are unchanged and the distance to the measured image vanishes for the hidden pixels, and the second one holds since the ground state of $\hat H(\x')$ has the lowest energy. For the Gibbs state $\hat\rho$ of $\hat H(\x)$ with the entropy $\mathcal S(\hat\rho)$ the free energy does not increase either,
\begin{equation}
\begin{split}
F_\beta(\x)&=\Tr[\hat\rho\hat H(\x)]-T\,\mathcal S(\hat\rho)\\
&\ge\Tr[\hat\rho\hat H(\x')]-T\,\mathcal S(\hat\rho)\ge F_\beta(\x') ,
\end{split}
\label{eq:recall_free_energy}
\end{equation}
since Eq.~\eqref{eq:energy_identity} holds also for the expectation values in $\hat\rho$, and since the free energy is the minimum of $\Tr[\hat\rho'\hat H(\x')]-T\,\mathcal S(\hat\rho')$ over all the states $\hat\rho'$.

The hidden pixels are inferred from the visible ones by means of the learned correlations. The visible pixels select a state of the qudit, and this state assigns an expectation value also to the operators of the hidden pixels. The restored pixels change the Hamiltonian and thus the state, until the image and the state are consistent with each other.

Figure~\ref{fig:recall} shows the result for the upper half of the images as the input. Most of the restored images are assigned to the correct class, much more often than the incomplete ones, and the share increases also if the lower half or randomly chosen pixels are shown, although only slightly for the lower half of the digits.

The restored part is a typical continuation of the visible one and not a copy of the original image. It is blurred, and for MNIST in the ground state its pixel values are only slightly closer to the original ones than those of the mean image of the data, so that it is mainly the class which is restored. If the upper half is similar for several classes, the image can be completed incorrectly.

\subsection{Generation of new instances}
\label{sec:images}

\begin{figure}[!t]
\centering
\includegraphics[width=\columnwidth]{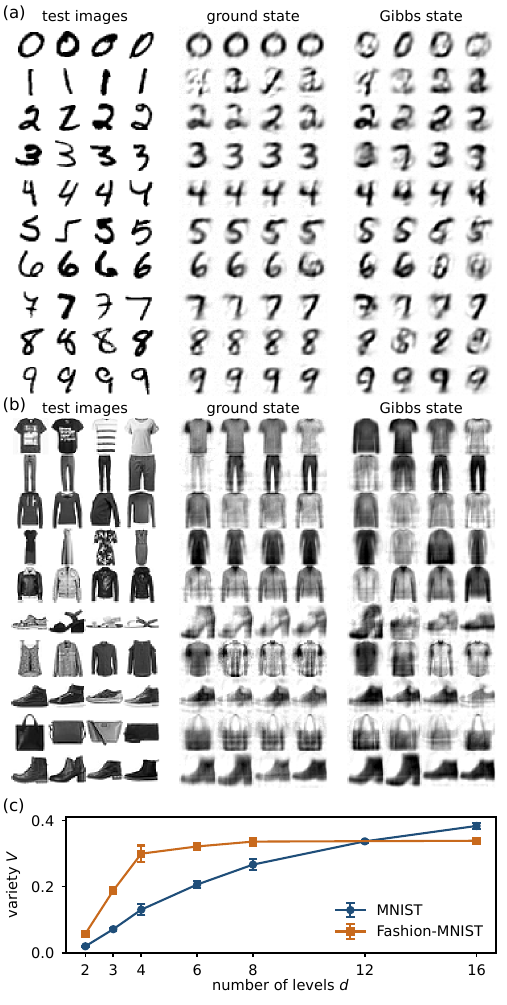}
\caption{Test images (left) and images generated with the qudit ($d=8$, $g=3$) in the ground state (middle) and in the Gibbs state (right), for (a) MNIST and (b) Fashion-MNIST. Each row corresponds to one class, and the first four generated images are shown without any selection. (c) Variety $V$, Eq.~\eqref{eq:variety}, of the images generated with the ground state for different numbers of levels $d$ (mean and standard deviation over three trainings, five for $d=8$, and one for Fashion-MNIST with $d=16$).}
\label{fig:gallery}
\end{figure}

In the recall the visible pixels determine which image is restored, whereas in the generation there are no visible pixels, and their role is taken over by the label, which selects the class, and by the random kicks, which make the images within the class different. Figure~\ref{fig:gallery} shows images generated in this way by a qudit with $d=8$. In the ground state and for $g=3$ most of them belong to the requested class for both data sets. For MNIST the weakest class is the digit $1$, for which a large part of the images is damaged. The generated digits are not copies of the training images as rendered by the qudit, since their distance to the nearest measured image of a training image is larger than that of the measured test images.

The generated images of one class are, however, much closer to each other than the real ones. In the ground state they share one or a few shapes, whereas the test images contain different ways of writing the same digit and different cuts of the same garment. For a qubit only about one half of the images of MNIST belong to the requested class, and the images of one class are nearly identical. With increasing $d$ the right-class share first increases and then saturates. The variety continues to increase for MNIST, more and more slowly, whereas for Fashion-MNIST it hardly changes above a few levels [Fig.~\ref{fig:gallery}(c)].

\subsection{Test of the class limit}
\label{sec:levels}

\begin{figure}[t]
\centering
\includegraphics[width=\columnwidth]{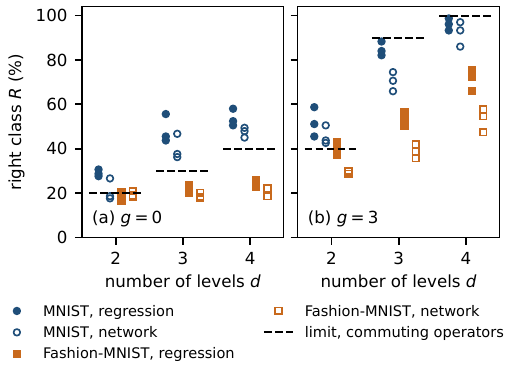}
\caption{Right-class share of the images generated in the ground state by qudits with fewer levels than classes ($K=10$), (a) without the label amplification ($g=0$) and (b) with the label amplification $g=3$ of Eq.~\eqref{eq:target}. Full symbols refer to the logistic regression and open symbols to the convolutional network, each for three trainings. The dashed lines show the largest share which is possible for commuting operators, given by Eq.~\eqref{eq:bound} in (a) and by Eq.~\eqref{eq:bound_g} in (b).}
\label{fig:levels}
\end{figure}

According to Sec.~\ref{sec:bound}, commuting operators can generate only a limited number of classes in the ground state. The trained qudits make use of the non-commutativity if they exceed this limit. We therefore consider qudits with $d=2$, $3$ and $4$ levels and ten requested classes, and we compare the right-class share with the largest value which is possible for commuting operators (Fig.~\ref{fig:levels}). The limit holds for any classifier, so that both classifiers can be used, and a share above the limit proves that the trained operators do not commute, whereas a share below it gives no information.

For MNIST without the label amplification the share lies above the limit for $d=3$ and $4$ in each training and for both classifiers. For $d=2$ this is the case in each training for the regression, but only in one of three trainings for the network. The label amplification raises the limit to $d^2/K$, which is close to one already for $d=3$, so that only $d=2$ is a meaningful test, in which the limit is again exceeded in each training. The qudit thus generates more classes than a commuting model with the same number of levels could generate.

For Fashion-MNIST the limit is exceeded only slightly and only in single trainings for $d=2$, and the share is below it for $d=3$ and $4$, so that no general conclusion can be drawn. The garments are more difficult to generate, and they require a larger $d$ and the label amplification.

\subsection{Variety of the generated images}
\label{sec:cloning}

The variety within a class originates from the random kicks, since without them the generated images of a class are nearly identical. The kicks can act in two ways, namely they can select one of many stored images, or they can move the image around a few of them.

The two cases are distinguished by the continuation of the generation without the kicks. For MNIST the images of a class then reach only a few different end points, and most of the variance within the class is a variance around these points. The generated images therefore fluctuate around a few stable images, which are prototypes of the class. They are the stable fixed points of Eq.~\eqref{eq:update} without the kicks, which for $g=0$ and without the restriction to $[0,1]$ are the minima of the energy. 

A second test makes use of two copies of the same trajectory~\cite{Biroli2024}. The generation is carried out until a given noise strength is reached, the current image is copied, and the two copies are continued with independent kicks. In a memory which returns one of its stored images the noise is at some point too weak to change the selected image, so that two copies which are separated later end at the same one. For the qudit, on the other hand, the two returned images are different even if the copies are separated only shortly before the end, in agreement with the fluctuations around the prototypes.

The origin of the fluctuations can be seen in the shape of the landscape at $g=0$. At its minima for a given label several eigenvalues of the susceptibility are close to one, i.e., there are a few soft directions (Sec.~\ref{sec:response}), along which the kicks move the image easily. Additional levels contribute mainly stiff directions, which is consistent with the slow increase of the variety with $d$, although the variety is calculated at $g=3$, where the responses of two ground states are combined. The linear response of Eq.~\eqref{eq:variance} accounts for the increase of the fluctuations at small $d$ only, and it underestimates their size, since the kicks are not small.

\subsection{Generation with the qudit in the Gibbs state}
\label{sec:thermal}

\begin{figure}[t]
\centering
\includegraphics[width=\columnwidth]{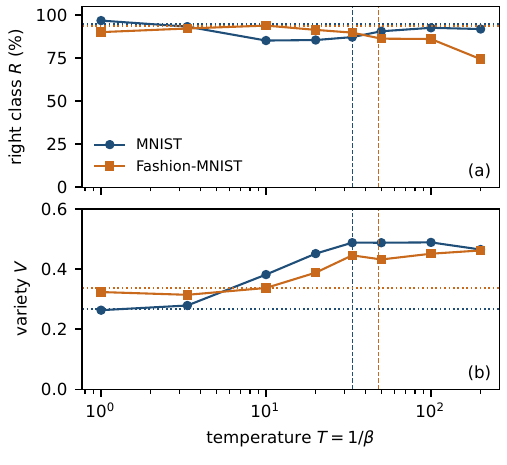}
\caption{(a) Right-class share $R$ and (b) variety $V$, Eq.~\eqref{eq:variety}, of the generated images for different temperatures $T$ of the qudit ($d=8$, $g=3$). Each point corresponds to one training, in which the temperature is kept fixed, and the images are generated at the same temperature. The dotted lines show the mean values for the ground state, and the dashed lines the temperatures which are found if $\beta$ is trained.}
\label{fig:temperature}
\end{figure}
Each step of the generation uses two Hamiltonians, $\hat H(\x^{(t)},\y,s_t)$ with the label and $\hat H(\x^{(t)},\mathbf 0,s_t)$ without it, and an image is measured for each of them. Let $\y'$ denote the class vector of one of the two, i.e., $\y'=\y$ or $\y'=\mathbf 0$. The energies $\epsilon_m$ and the eigenstates $|\psi_m\rangle$ are those of the Hamiltonian of Eq.~\eqref{eq:hamiltonian} for the current image, this class vector and the current noise strength,
\begin{equation}
\hat H(\x^{(t)},\y',s_t)\,|\psi_m\rangle=\epsilon_m|\psi_m\rangle ,\qquad m=0,\dots,d-1 .
\label{eq:gibbs_eigen}
\end{equation}
So far the image has been measured in the ground state $|\psi_0\rangle$, which is now replaced by the Gibbs state of Eq.~\eqref{eq:gibbs},
\begin{equation}
\hat\rho=\sum_{m=0}^{d-1}p_m|\psi_m\rangle\langle\psi_m| ,\qquad p_m=\frac{e^{-\epsilon_m/T}}{\sum_{m'=0}^{d-1}e^{-\epsilon_{m'}/T}} ,
\label{eq:gibbs_levels}
\end{equation}
where $T=1/\beta$ is the temperature of the qudit. The measured image $\sum_mp_m\langle\psi_m|\hat X_{ij}|\psi_m\rangle$ is then an average over the populated levels.

The mean energy of the qudit is $U=\Tr[\hat\rho\hat H]=\sum_mp_m\epsilon_m$. The landscape in which the image descends is, however, the free energy $F_\beta=U-T\,\mathcal S(\hat\rho)$, since according to Eq.~\eqref{eq:gibbs_image} its gradient determines the measured image, and only for $T\to0$ do both reduce to the ground-state energy. While the Hamiltonian and its Gibbs state change from step to step, the temperature $T$ is constant during the generation, in contrast to the strength $s_t$ of the classical random kicks. It is trained together with the operators, and in the solutions which are considered here it converges to a value for which the lowest few levels are populated.

The Gibbs state classifies the images as well as the ground state, and it restores the incomplete images equally well or better (Fig.~\ref{fig:recall}). The generated images are more varied, whereas fewer of them belong to the requested class (Fig.~\ref{fig:gallery}). The larger variety is not only a consequence of the wrong images, since it is found also among the images of the requested class alone, and also if the label amplification in the ground state is reduced until both states have the same right-class share. In this case the test images are slightly closer to the images generated in the Gibbs state than to those generated in the ground state, if the distance is measured between the features of the convolutional network, whereas the distance between the pixels shows no clear difference.

Figure~\ref{fig:temperature} shows the dependence on the temperature for qudits which are trained and used at a fixed $T$. At low temperatures the excited levels are hardly populated and the variety is the same as in the ground state. It becomes larger when the temperature approaches the trained one, above which it hardly changes. The right-class share remains high in most of the range, and it decreases clearly only for Fashion-MNIST at the highest temperature.

The temperature has to be present both in the training and in the generation. Operators trained in the Gibbs state and used in the ground state give images which are nearly as varied as those of operators trained in the ground state with the same right-class share, whereas operators trained in the ground state lose the class if they are used at the trained temperature of the Gibbs state. The finite temperature thus leads to a different trained landscape, in which the measured image can respond to the input in more directions (Sec.~\ref{sec:response}).

In comparison with the qudit, modern Hopfield networks which are trained with an equal parameter budget generate less varied images at a comparable right-class share, see Appendix~\ref{app:memory}, whereas a network which is constructed without training exceeds the qudit in the ground state for MNIST at $g=3$.

\subsection{Training with a finite number of measurements}
\label{sec:finite}

\begin{figure}[t]
\centering
\includegraphics[width=\columnwidth]{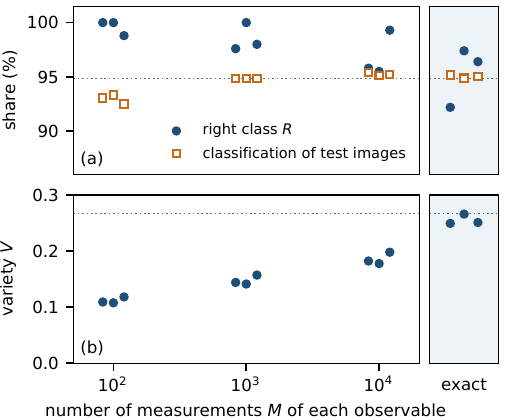}
\caption{Training with the gradients of Eqs.~\eqref{eq:rec_measured} and~\eqref{eq:ce_measured}, for which each observable $\hat\Lambda_\mu$ is measured $M$ times in each state (MNIST, $d=8$, ground state). (a) Share of the test images which are classified correctly by the qudit, and right-class share $R$ of the generated images. (b) Variety $V$ of the generated images, Eq.~\eqref{eq:variety}. Each point corresponds to one training, the shifted images have the distance $\delta\lvert\mathbf r\rvert=0.4$ from the noisy one, and the images are generated with $g=3$ and with exact expectation values. The shaded panels show the training with exact Born probabilities. The dotted lines show the mean values of $R$ and $V$ for the training with automatic differentiation.}
\label{fig:tomography}
\end{figure}

On a device the expectation values $n_\mu$ are estimated from a finite number of measurements, and the statistical errors enter the gradients. We therefore repeat the training for MNIST with $d=8$ in a simulation of the procedure of Sec.~\ref{sec:gradient}, in which each observable is measured $M$ times in each of the $3+K$ states. The outcomes are drawn from the probabilities in the ground state, and the residual, the shifted images, the class probabilities and the gradients are calculated only from the estimated values.

With exact Born probabilities the gradients obtained from the shifted images lead to the same quality and variety of the images as the automatic differentiation (Fig.~\ref{fig:tomography}). For a finite $M$ the statistical error of a single gradient becomes larger than the gradient itself towards the end of the training. The training nevertheless converges, since the errors of the subsequent steps are independent and are partly averaged out by the optimisation. Even with a hundred measurements of each observable the accuracy of the classification is only slightly reduced, and nearly all the generated images belong to the requested class.

The variety, however, decreases with a decreasing number of measurements, i.e., the images of one class become more similar to each other. The large right-class share at small $M$ is therefore not a sign of a better model. A small number of measurements is sufficient to learn the classes, whereas the differences between the images within a class require more of them.

\section{Conclusions}
\label{sec:discussion}

In this work we have proposed a quantum diffusion model with a single qudit. The classical images are embedded into Hermitian operators, one for each pixel, which together with the operators of the classes and of the noise strength determine the Hamiltonian of the qudit for a given input. The operators are trained so that a measurement in the ground state or in the Gibbs state removes the noise from the image. The energy which is learned in this way acts as an associative memory that completes partial images, and in combination with the denoising diffusion the same operators generate new images from noise.

For commuting operators the qudit is a modern Hopfield network, in which each level stores one image, and in the ground state the number of levels limits the number of classes which can be generated. For non-commuting operators the images form a continuous family and there is no such limit, as has been shown for a qubit, and the qudits trained on handwritten digits make use of this possibility.

The generated images resemble the requested class, and they fluctuate around a few prototypes of this class. At a finite temperature the images are more varied, although less often of the requested class. The gradients of the loss function are expressed analytically by expectation values, which are obtained from a tomography of the qudit, and the generation requires only the same measurements. The classes can be learned from a small number of measurements, whereas the variety of the images requires more of them. The construction can also be formulated for several qudits, and it opens the route to generative learning with many-qudit energy-based models.

\section*{Data availability}

The code, the numerical details and the notebook are available at \url{https://github.com/MarcinPlodzien/qudit-energy-based-generative-model}~\cite{Quimera}.

\appendix

\section{Gradients from measured observables}
\label{app:gradient}

The gradients of the two terms of the loss function, Eq.~\eqref{eq:loss}, are obtained from the first derivatives of the energy, so that no derivative of the quantum state is required.

\subsection{Derivative of the energy and of the free energy}

Let $\theta$ denote any parameter of the Hamiltonian, i.e., a coefficient of the operators or an intensity of the image. The derivative of $E=\langle\psi_0|\hat H|\psi_0\rangle$ reads
\begin{equation}
\partial_\theta E=\langle\psi_0|\partial_\theta\hat H|\psi_0\rangle+E\,\partial_\theta\langle\psi_0|\psi_0\rangle=\langle\psi_0|\partial_\theta\hat H|\psi_0\rangle ,
\label{eq:app_hf}
\end{equation}
where $\hat H|\psi_0\rangle=E|\psi_0\rangle$ has been used, and where the second term vanishes for a normalised state. For the Gibbs state the cyclic property of the trace gives $\partial_\theta\Tr[e^{-\beta\hat H}]=-\beta\Tr[e^{-\beta\hat H}\partial_\theta\hat H]$ although $\hat H$ and $\partial_\theta\hat H$ do not commute, and therefore
\begin{equation}
\partial_\theta F_\beta=-\frac1\beta\,\partial_\theta\ln\Tr[e^{-\beta\hat H}]=\Tr[\hat\rho\,\partial_\theta\hat H] .
\label{eq:app_hf_gibbs}
\end{equation}

The derivative with respect to the inverse temperature follows from the same definition of the free energy,
\begin{equation}
\frac{\partial F_\beta}{\partial\ln\beta}=\Tr[\hat\rho\hat H]-F_\beta=\frac{\mathcal S(\hat\rho)}{\beta} ,
\label{eq:app_beta}
\end{equation}
where $\mathcal S(\hat\rho)=-\Tr[\hat\rho\ln\hat\rho]$ is the entropy of the Gibbs state.

\subsection{Reconstruction loss}

Let us consider a fixed class vector $\y'$ and a fixed noise strength $s$, and let us write $E(\x')$ for the ground-state energy of $\hat H(\x',\y',s)$ as a function of the image and of the coefficients $\theta$. The noisy image $\xt$ and the clean image $\x$ do not depend on the coefficients, so that the derivative of $\ell_{\rm rec}=\sum_{ij}r_{ij}^2$ with the residual $r_{ij}=\bar x_{ij}(\xt)-x_{ij}$ is given by
\begin{equation}
\frac{\partial\ell_{\rm rec}}{\partial\theta}=2\sum_{i,j=1}^{L}r_{ij}\,\frac{\partial\bar x_{ij}(\xt)}{\partial\theta} .
\label{eq:app_chain}
\end{equation}
According to Eq.~\eqref{eq:hf}, the measured image is itself a derivative of the energy, $\bar x_{ij}(\x')=x'_{ij}-\partial E(\x')/\partial x'_{ij}$, in which the first term does not depend on $\theta$. For a nondegenerate ground state the energy is a smooth function of the image and of the coefficients, the order of the two derivatives can be exchanged, and with Eq.~\eqref{eq:app_hf} one finds
\begin{equation}
\frac{\partial\bar x_{ij}(\x')}{\partial\theta}=-\frac{\partial}{\partial x'_{ij}}\frac{\partial E(\x')}{\partial\theta}=-\frac{\partial G_\theta(\x')}{\partial x'_{ij}} ,
\label{eq:app_exchange}
\end{equation}
where $G_\theta(\x')$ is the expectation value of $\partial_\theta\hat H(\x')$ defined in Eq.~\eqref{eq:G}, in which both the state and the operator are taken at the image $\x'$. The response of the measured image to a coefficient of the operators is thus equal to the response of an observable to the image. The insertion into Eq.~\eqref{eq:app_chain} gives
\begin{equation}
\begin{split}
\frac{\partial\ell_{\rm rec}}{\partial\theta}&=-2\sum_{i,j=1}^{L}r_{ij}\,\frac{\partial G_\theta(\x')}{\partial x'_{ij}}\Big|_{\x'=\xt}\\
&=-2\,(\mathbf r\cdot\nabla_{\x'})\,G_\theta(\x')\Big|_{\x'=\xt} ,
\end{split}
\label{eq:app_directional}
\end{equation}
i.e., the $L^2$ derivatives with respect to the pixels are combined into a single derivative along the residual, in which $\mathbf r$ is kept fixed.

A derivative along one direction is obtained from two points. The expansion
\begin{equation}
\begin{split}
G_\theta(\xt\pm\delta\mathbf r)={}&G_\theta(\xt)\pm\delta\,(\mathbf r\cdot\nabla)G_\theta(\xt)\\
&+\tfrac12\delta^2(\mathbf r\cdot\nabla)^2G_\theta(\xt)+O(\delta^3)
\end{split}
\label{eq:app_taylor}
\end{equation}
shows that the terms of the order zero and two cancel in the difference, so that
\begin{equation}
(\mathbf r\cdot\nabla)\,G_\theta(\xt)=\frac{G_\theta(\xt+\delta\mathbf r)-G_\theta(\xt-\delta\mathbf r)}{2\delta}+O(\delta^2) ,
\label{eq:app_difference}
\end{equation}
which leads to Eq.~\eqref{eq:gradient}. For the Gibbs state the same steps hold with $F_\beta$ in the place of $E$ and with $G_\theta=\Tr[\hat\rho\,\partial_\theta\hat H]$. For the parameter $\ln\beta$ the function $G_\theta$ is according to Eq.~\eqref{eq:app_beta} equal to $\mathcal S(\hat\rho)/\beta$, which is calculated from the density matrices of the two shifted images.

\subsection{Cross-entropy}

With the class probabilities of Eq.~\eqref{eq:class_prob} the loss of an image of class $k$ reads
\begin{equation}
\ell_{\rm ce}=\gamma E_k(\x)+\ln\sum_{k'=1}^{K}e^{-\gamma E_{k'}(\x)} .
\label{eq:app_ce}
\end{equation}
Its derivative contains only first derivatives of the class energies, and with Eq.~\eqref{eq:app_hf} it is given by
\begin{equation}
\frac{\partial\ell_{\rm ce}}{\partial\theta}=\gamma\sum_{k'=1}^{K}\bigl[\delta_{kk'}-p(k'\,|\,\x)\bigr]\,\langle\partial_\theta\hat H\rangle_{k'} ,
\label{eq:app_ce_gradient}
\end{equation}
where $\langle\cdot\rangle_{k'}$ is the expectation value in the ground state (or in the Gibbs state) of $\hat H(\x,\mathbf e_{k'},s_{\min})$, and where $\partial_\theta\hat H$ is taken for the same label.

The derivative with respect to the parameter $\gamma$ is obtained in the same way,
\begin{equation}
\frac{\partial\ell_{\rm ce}}{\partial\ln\gamma}=\gamma\Bigl[E_k(\x)-\sum_{k'=1}^{K}p(k'\,|\,\x)\,E_{k'}(\x)\Bigr] ,
\label{eq:app_gamma}
\end{equation}
so that it requires only the class energies themselves.

\subsection{Measured observables}

The observables $\partial_\theta\hat H$ are linear combinations of $\1$ and of the matrices $\hat\Lambda_\mu$. The coefficient $w_{ij,\mu}$ enters only the square $(\hat X_{ij}-x'_{ij}\1)^2/2$, whose two factors do not commute with $\hat\Lambda_\mu$ in general, and the derivative of the product gives
\begin{equation}
\frac{\partial\hat H(\x')}{\partial w_{ij,\mu}}=\frac12\bigl\{\hat X_{ij}-x'_{ij}\1,\hat\Lambda_\mu\bigr\} ,
\label{eq:app_observable}
\end{equation}
where $\{\hat A,\hat B\}=\hat A\hat B+\hat B\hat A$. For $\mu,\nu\ge1$ the anticommutators of the generalised Gell-Mann matrices are linear combinations of the same matrices and of the identity~\cite{Bertlmann2008},
\begin{equation}
\{\hat\Lambda_\mu,\hat\Lambda_\nu\}=\frac4d\,\delta_{\mu\nu}\1+2\sum_{\kappa=1}^{d^2-1}d_{\mu\nu\kappa}\hat\Lambda_\kappa ,
\label{eq:app_anticommutator}
\end{equation}
with the symmetric structure constants $d_{\mu\nu\kappa}=\Tr[\{\hat\Lambda_\mu,\hat\Lambda_\nu\}\hat\Lambda_\kappa]/4$. With the expansion of $\hat X_{ij}$ in Eq.~\eqref{eq:parametrisation} the observable of Eq.~\eqref{eq:app_observable} is
\begin{equation}
(w_{ij,0}-x'_{ij})\,\hat\Lambda_\mu+\frac12\sum_{\nu=1}^{d^2-1}w_{ij,\nu}\{\hat\Lambda_\nu,\hat\Lambda_\mu\} ,
\label{eq:app_observable_expanded}
\end{equation}
and with the Bloch vector $n_\mu(\x')=\langle\hat\Lambda_\mu\rangle$ of the state at the image $\x'$ its expectation value for $\mu\ge1$ is
\begin{equation}
\begin{split}
G_{w_{ij,\mu}}(\x')={}&\frac2d\,w_{ij,\mu}+\bigl(w_{ij,0}-x'_{ij}\bigr)\,n_\mu(\x')\\
&+\sum_{\nu,\kappa=1}^{d^2-1}d_{\mu\nu\kappa}\,w_{ij,\nu}\,n_\kappa(\x') ,
\end{split}
\label{eq:app_G_bloch}
\end{equation}
and for $\mu=0$ it is $\bar x_{ij}(\x')-x'_{ij}$. The coefficients of $\hat Y_{k'}$ and $\hat S$ are treated in the same way, with $y'_{k'}$ and $s$ in the place of $x'_{ij}$.

Let $n_\mu^{\pm}=n_\mu(\xt\pm\delta\mathbf r)$ denote the values for the two shifted images. In the difference $G_\theta(\xt+\delta\mathbf r)-G_\theta(\xt-\delta\mathbf r)$ the first term of Eq.~\eqref{eq:app_G_bloch} cancels, and the second one gives
\begin{equation}
\begin{split}
&(w_{ij,0}-\tilde x_{ij}-\delta r_{ij})\,n_\mu^{+}-(w_{ij,0}-\tilde x_{ij}+\delta r_{ij})\,n_\mu^{-}\\
&\quad=(w_{ij,0}-\tilde x_{ij})\bigl(n_\mu^{+}-n_\mu^{-}\bigr)-\delta\,r_{ij}\bigl(n_\mu^{+}+n_\mu^{-}\bigr) ,
\end{split}
\label{eq:app_second}
\end{equation}
where the last term originates from the shift of the pixel in the observable itself. The division by $-\delta$ leads to Eq.~\eqref{eq:rec_measured}, and for $\mu=0$ one finds in the same way
\begin{equation}
\frac{\partial\ell_{\rm rec}}{\partial w_{ij,0}}=2r_{ij}-\frac1\delta\sum_{\nu=1}^{d^2-1}w_{ij,\nu}\bigl(n_\nu^{+}-n_\nu^{-}\bigr)+O(\delta^2) .
\label{eq:app_rec_zero}
\end{equation}
The terms $r_{ij}(n_\mu^++n_\mu^-)$ and $2r_{ij}$ originate from the shift of the pixels. The class vector and the noise strength are not shifted, so that these terms are absent for the coefficients of $\hat Y_{k'}$ and $\hat S$, and $w_{ij,0}-\tilde x_{ij}$ is replaced by $v_{k',0}-y'_{k'}$ and $q_0-s$, respectively.

For the cross-entropy Eq.~\eqref{eq:app_G_bloch} is inserted into Eq.~\eqref{eq:app_ce_gradient} at the clean image $\x$ for each of the candidate labels. Since the numbers $\delta_{kk'}-p(k'\,|\,\x)$ sum up to zero, the term which does not depend on the state cancels, and the remaining ones contain the measured values only in the combination $N_\mu$ of Eq.~\eqref{eq:N}, which leads to Eq.~\eqref{eq:ce_measured}. For $\mu=0$ the derivative is $\gamma\sum_{\nu\ge1}w_{ij,\nu}N_\nu$. The same equations hold for $\hat S$ with $q_0-s_{\min}$ in the place of $w_{ij,0}-x_{ij}$. In the case of a class operator $\hat Y_j$, however, the number which is subtracted from the operator depends on the candidate label, since the entry $j$ of $\mathbf e_{k'}$ is $\delta_{jk'}$, and it has to be kept under the sum over $k'$,
\begin{equation}
\begin{split}
\frac{\partial\ell_{\rm ce}}{\partial v_{j,\mu}}=\gamma\Bigl[&v_{j,0}N_\mu+\sum_{\nu,\kappa=1}^{d^2-1}d_{\mu\nu\kappa}\,v_{j,\nu}N_\kappa\\
&-\bigl(\delta_{jk}-p(j\,|\,\x)\bigr)\,n_\mu^{(j)}\Bigr]
\end{split}
\label{eq:app_ce_class}
\end{equation}
for $\mu\ge1$, and $\gamma\,[\sum_{\nu\ge1}v_{j,\nu}N_\nu-\delta_{jk}+p(j\,|\,\x)]$ for $\mu=0$.

The gradient of the reconstruction loss is therefore obtained in four steps. (i) The qudit is prepared in the ground state (or in the Gibbs state) for the noisy image $\xt$, the values $n_\mu$ are obtained by the tomography, and the measured image of Eq.~\eqref{eq:bloch} gives the residual $\mathbf r$. (ii) The two images $\xt\pm\delta\mathbf r$ are calculated on a classical computer, and each of them defines a new Hamiltonian. (iii) The tomography is performed for the states of these two Hamiltonians. (iv) The gradient with respect to all the pixel coefficients is calculated from the two sets of values by Eqs.~\eqref{eq:rec_measured} and~\eqref{eq:app_rec_zero}, and in the same way for the other operators.

\subsection{Tomography of the qudit}

The matrices $\hat\Lambda_\mu$, whose expectation values $n_\mu$ are measured in the tomography, consist of three groups~\cite{Bertlmann2008,Thew2002}, and we number the levels by $j=0,\dots,d-1$. For each pair of levels $j<k$ there is a symmetric matrix $|j\rangle\langle k|+|k\rangle\langle j|$ and an antisymmetric matrix $-i|j\rangle\langle k|+i|k\rangle\langle j|$, whose eigenvalues are $1$, $-1$ and $0$. The eigenstates with the eigenvalues $\pm1$ are $(|j\rangle\pm|k\rangle)/\sqrt2$ and $(|j\rangle\pm i|k\rangle)/\sqrt2$, respectively, and the expectation values are therefore differences of two probabilities,
\begin{equation}
\begin{split}
n^{\rm s}_{jk}&=P\Bigl(\tfrac{|j\rangle+|k\rangle}{\sqrt2}\Bigr)-P\Bigl(\tfrac{|j\rangle-|k\rangle}{\sqrt2}\Bigr)=2\,{\rm Re}\,\rho_{jk} ,\\
n^{\rm a}_{jk}&=P\Bigl(\tfrac{|j\rangle+i|k\rangle}{\sqrt2}\Bigr)-P\Bigl(\tfrac{|j\rangle-i|k\rangle}{\sqrt2}\Bigr)=-2\,{\rm Im}\,\rho_{jk} ,
\end{split}
\label{eq:app_pairs}
\end{equation}
where $P(\varphi)=\langle\varphi|\hat\rho|\varphi\rangle$ is the probability to find the qudit in the state $|\varphi\rangle$, and $\rho_{jk}=\langle j|\hat\rho|k\rangle$. The remaining $d-1$ matrices are diagonal, and their expectation values follow from the populations $\rho_{jj}$ of the levels,
\begin{equation}
n^{\rm d}_l=\sqrt{\frac{2}{l(l+1)}}\Bigl(\sum_{j=0}^{l-1}\rho_{jj}-l\,\rho_{ll}\Bigr) ,\qquad l=1,\dots,d-1 ,
\label{eq:app_diagonal}
\end{equation}
which are all obtained from a measurement in a single basis.

A measurement in another basis $|\varphi_m\rangle=\hat U^\dagger|m\rangle$ is carried out by the unitary operation $\hat U$ and a subsequent measurement of the populations, since
\begin{equation}
P(\varphi_m)=\langle m|\hat U\hat\rho\,\hat U^\dagger|m\rangle .
\label{eq:app_rotation}
\end{equation}
For the states in Eq.~\eqref{eq:app_pairs} the operation $\hat U$ acts only on the levels $j$ and $k$. The tomography thus requires operations between pairs of levels and the measurement of the populations. As the probabilities in one basis sum up to one, each basis gives $d-1$ independent numbers, and at least $(d^2-1)/(d-1)=d+1$ bases are required for a general density matrix. With the bases of Eq.~\eqref{eq:app_pairs} disjoint pairs of levels are measured simultaneously, which gives $2d-1$ bases for even $d$, including the one of the populations.

The probabilities are estimated by the relative frequencies of the outcomes in repeated preparations and measurements of the same state. The $d^2-1$ values obtained in this way determine the measured image by Eq.~\eqref{eq:bloch}, the class energies, since the Hamiltonian is a linear combination of $\1$ and of the matrices $\hat\Lambda_\mu$, and the density matrix by Eq.~\eqref{eq:tomography}. The latter gives the entropy, which enters the free energies and Eq.~\eqref{eq:app_beta}.

\section{Response of the measured image}
\label{app:response}

The response of the measured image to the input, Eqs.~\eqref{eq:chi} and~\eqref{eq:chi_beta}, and the variance of the returned images, Eq.~\eqref{eq:variance}, are derived for a fixed label and a fixed noise strength.

\subsection{Ground state}

If the image is changed from $\x$ to $\x+\epsilon\,\mathbf a$ with a small number $\epsilon$, the Hamiltonian of Eq.~\eqref{eq:expanded} changes by $-\epsilon\hat A_{\mathbf a}$ with $\hat A_{\mathbf a}=\sum_{kl}a_{kl}\hat X_{kl}$, up to a multiple of the identity which does not influence the state. The first order of the perturbation theory gives the change of the ground state
\begin{equation}
|\delta\psi_0\rangle=\epsilon\sum_{m=1}^{d-1}\frac{\langle\psi_m|\hat A_{\mathbf a}|\psi_0\rangle}{\epsilon_m-\epsilon_0}\,|\psi_m\rangle ,
\label{eq:app_state}
\end{equation}
where the negative sign of the perturbation has been absorbed in the denominator. The measured pixel changes by $\delta\bar x_{ij}=2\,{\rm Re}\,\langle\psi_0|\hat X_{ij}|\delta\psi_0\rangle$, and for a change of the single pixel $(k,l)$, i.e., for $\hat A_{\mathbf a}=\hat X_{kl}$, the ratio $\delta\bar x_{ij}/\epsilon$ is the susceptibility of Eq.~\eqref{eq:chi}.

For an arbitrary direction $\mathbf a$ one obtains
\begin{equation}
\mathbf a^{T}\chi\,\mathbf a=2\sum_{m=1}^{d-1}\frac{\lvert\langle\psi_m|\hat A_{\mathbf a}|\psi_0\rangle\rvert^2}{\epsilon_m-\epsilon_0}\ge0 ,
\label{eq:app_quadratic}
\end{equation}
so that $\chi$ is positive semidefinite, and $\chi\mathbf a=0$ if this expression vanishes. This is the case if the $d-1$ complex numbers $\langle\psi_m|\hat A_{\mathbf a}|\psi_0\rangle$ vanish. These are $2d-2$ real linear conditions for $\mathbf a$, so that the kernel of $\chi$ has at least $L^2-(2d-2)$ dimensions and its rank is at most $2d-2$.

\subsection{Gibbs state}

For the Gibbs state the perturbation $-\epsilon\hat A_{\mathbf a}$ appears in the exponent and does not commute with $\hat H$ in general. The derivative of the exponential function is then given by
\begin{equation}
\frac{\partial}{\partial\epsilon}e^{-\beta(\hat H-\epsilon\hat A_{\mathbf a})}\Big|_{\epsilon=0}=\beta\int_0^1\!dt\,e^{-\beta t\hat H}\hat A_{\mathbf a}\,e^{-\beta(1-t)\hat H} .
\label{eq:app_duhamel}
\end{equation}
The division by the partition function, whose derivative is $\beta\Tr[e^{-\beta\hat H}\hat A_{\mathbf a}]$, leads to
\begin{equation}
\frac{\partial\hat\rho}{\partial\epsilon}=\beta\int_0^1\!dt\,\hat\rho^{\,t}\,\delta\hat A_{\mathbf a}\,\hat\rho^{\,1-t} ,
\label{eq:app_rho}
\end{equation}
where $\delta\hat A_{\mathbf a}=\hat A_{\mathbf a}-\1\Tr[\hat\rho\hat A_{\mathbf a}]$. The response along $\mathbf a$ is $\Tr[(\partial_\epsilon\hat\rho)\hat A_{\mathbf a}]$, in which $\hat A_{\mathbf a}$ can be replaced by $\delta\hat A_{\mathbf a}$, since the trace of $\partial_\epsilon\hat\rho$ vanishes, and this is Eq.~\eqref{eq:chi_beta}.

The integral is calculated in the eigenbasis of the Hamiltonian, in which $\hat\rho$ has the eigenvalues $p_m$,
\begin{equation}
\mathbf a^{T}\chi_\beta\,\mathbf a=\beta\sum_{m,m'=0}^{d-1}\frac{p_m-p_{m'}}{\ln p_m-\ln p_{m'}}\,\lvert\langle\psi_m|\delta\hat A_{\mathbf a}|\psi_{m'}\rangle\rvert^2 ,
\label{eq:app_kubo}
\end{equation}
where the fraction is replaced by $p_m$ if $p_m=p_{m'}$. All the fractions are positive, so that the response vanishes only for $\delta\hat A_{\mathbf a}=0$, i.e., if $\hat A_{\mathbf a}$ is proportional to the identity. For $\beta\to\infty$ only the terms with $m=0$ or $m'=0$ remain. The term $m=m'=0$ vanishes, since $\langle\psi_0|\hat A_{\mathbf a}|\psi_0\rangle-\Tr[\hat\rho\hat A_{\mathbf a}]$ is exponentially small in $\beta$, whereas the terms $(0,m)$ and $(m,0)$ are equal, and with $\ln p_0-\ln p_m=\beta(\epsilon_m-\epsilon_0)$ Eq.~\eqref{eq:app_quadratic} is recovered.

\subsection{Variance of the returned images}

Let $\x^*$ be a minimum of the energy, and let $u_t$ denote the component of $\x^{(t)}-\x^*$ along an eigenvector of $\chi$ with the eigenvalue $c_a$. Close to the minimum the measured image deviates from $\x^*$ by $c_au_t$ along this direction, and the update of Eq.~\eqref{eq:update} at $g=0$ and at a constant noise strength $s$ becomes
\begin{equation}
u_{t+1}=\bigl[1-\eta(1-c_a)\bigr]u_t+\sqrt{2\eta}\,s\,\xi_t ,
\label{eq:app_linear}
\end{equation}
where $\xi_t$ is a standard Gaussian variable which is independent of $u_t$.

In the stationary state the variances of $u_{t+1}$ and $u_t$ are equal to the same number $\sigma_a^2$, so that $\sigma_a^2=[1-\eta(1-c_a)]^2\sigma_a^2+2\eta s^2$, which gives
\begin{equation}
\sigma_a^2=\frac{s^2}{(1-c_a)\bigl[1-\eta(1-c_a)/2\bigr]}\approx\frac{s^2}{1-c_a}
\label{eq:app_stationary}
\end{equation}
for small $\eta$. The returned image is the measured one, whose deviation is $c_au_t$, and its variance is therefore $v_a=c_a^2\sigma_a^2$, i.e., Eq.~\eqref{eq:variance}.

\section{Modern Hopfield network with an equal parameter budget}
\label{app:memory}

\begin{figure}[t]
\centering
\includegraphics[width=\columnwidth]{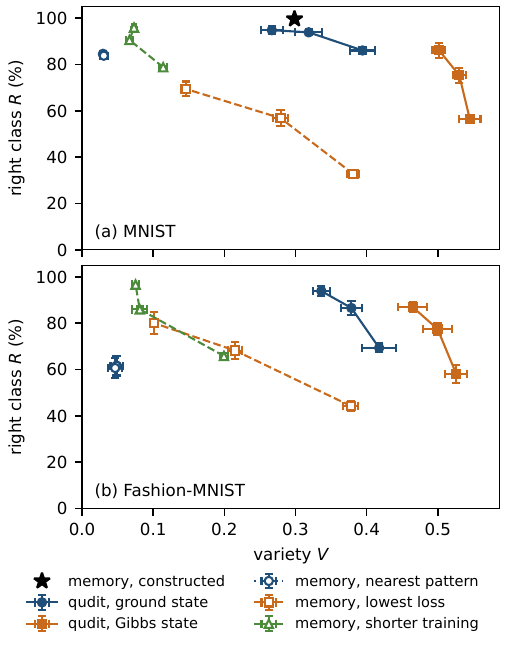}
\caption{Right-class share $R$ and variety $V$, Eq.~\eqref{eq:variety}, of the images generated by the qudit with $d=8$ (full symbols, $g=1,2,3$) and by modern Hopfield networks with $64$ patterns (memory, open symbols, $g=3,10,40$), for (a) MNIST and (b) Fashion-MNIST. The points show the mean and the standard deviation over five trainings (three for the qudit in the Gibbs state). For the qudit $R$ increases with $g$. The star denotes a memory with $60$ patterns which is constructed without training.}
\label{fig:memory}
\end{figure}

A qudit with $d$ levels has $(L^2+K+1)\,d^2$ coefficients, whereas for commuting operators only the $(L^2+K+1)\,d$ diagonal elements remain. A classical memory with $d^2$ patterns has therefore the same number of parameters as the qudit. We compare the qudit with $d=8$ with the modern Hopfield network of Eq.~\eqref{eq:hopfield} with $64$ patterns, each of which consists of an image, a class vector and a noise strength. The memory is trained with the same loss function and used in the same generation procedure, and either the nearest pattern or the weighted mean of Eq.~\eqref{eq:attention} is returned. The memory which returns the nearest pattern is trained separately in this limit. For the weighted mean we consider the training with the lowest loss ($20\,000$ steps with the learning rate $10^{-2}$, which are used also for the nearest pattern) and a shorter one with a smaller learning rate ($6000$ steps with $10^{-3}$).

At the lowest loss the memory with the weighted mean classifies the images as accurately as the qudit, whereas the generated images are different (Fig.~\ref{fig:memory}). The trained memories either keep the requested class with a small variety, or they reach a larger variety and lose the class. With the nearest pattern the variety almost vanishes, since only a few different images are returned for each class. The qudit in the Gibbs state combines a larger variety with a high right-class share for both data sets.

This difference is a property of the trained memories and not of the classical memory itself. For MNIST a memory can be constructed without any training from the mean image and the leading principal components of each class, with parameters which are selected by the values of $R$ and $V$. It exceeds the qudit in the ground state at $g=3$ in both quantities, whereas its variety remains below that of the qudit in the Gibbs state. The comparison thus shows how the two models behave for the same training procedure, and it does not imply an advantage of the qudit over classical models.

\section{Numerical details}
\label{app:numerics}

The operators are trained on the full training set of each data set with the Adam algorithm~\cite{Kingma2014}, for $6000$ steps with the learning rate $3\times10^{-3}$ and with minibatches of $256$ images. The ground states and the Gibbs states are obtained by an exact diagonalisation, and the gradients by automatic differentiation with JAX~\cite{JAX}. For the Gibbs state the training of Fashion-MNIST has to start from a high temperature, since a start at a low temperature remains in the ground state.

At $d=8$ the qudit classifies $95\%$ of the test images of MNIST and $84\%$ of those of Fashion-MNIST correctly. The right-class share and the variety are calculated from $100$ generated and $100$ test images of each class. The two classifiers are trained on images of the training set, and they are applied to test images and to generated images in the same way.

The values for each training, the accuracies of the classifiers, the checks of the measures and of the gradient, and the training and the generation with a finite number of measurements are given in the repository, together with a notebook in which the equations of the paper are derived and verified.

\bibliography{refs}

\end{document}